\documentclass[modern]{aastex701}
\usepackage[utf8]{inputenc}
\usepackage{amsmath}
\usepackage{xspace}
\usepackage{graphicx}
\usepackage{bm}
\usepackage{comment}
\usepackage{url}

\DeclareRobustCommand{\collab}{\ifhmode\unskip\fi}

\newcommand{\catwise}{\textsl{CatWISE}\xspace}
\newcommand{\catwisetwentytwenty}{\textsl{CatWISE2020}\xspace}
\newcommand{\quaia}{\textsl{Quaia}\xspace}
\newcommand{\gaia}{\textsl{Gaia}\xspace}
\newcommand{\wise}{\textsl{WISE}\xspace}
\newcommand{\neowise}{\textsl{NEOWISE}\xspace}
\newcommand{\unwise}{\textsl{unWISE}\xspace}
\newcommand{\nvss}{\textsl{NVSS}\xspace}
\newcommand{\spherex}{\textsl{SPHEREx}\xspace}
\newcommand{\vobs}{\boldsymbol{v}_0}
\newcommand{\dd}{\mathrm{d}}
\DeclareMathOperator*{\argmax}{argmax}

\newcommand{\w}{\mathrm{W}}
\newcommand{\g}{\mathrm{G}}
\newcommand{\npix}{n_\mathrm{pix}}
\newcommand{\nside}{N_\mathrm{side}}
\newcommand{\dipvec}{\vec{\mathcal D}}
\newcommand{\dipamp}{\mathcal D}

\begin{document}

\title{Cosmic isotropy and the dipole in the distribution of \textsl{Quaia} quasars}
\author[0000-0001-6069-5383]{Abby E. Williams}
\affiliation{Department of Physics, The University of Chicago, 5640 South Ellis Avenue, Chicago, IL 60637, USA}
\affiliation{California Institute of Technology, 1200 E. California Boulevard, Pasadena, CA 91125, USA}
\affiliation{Center for Cosmology and Particle Physics, Department of Physics, New York University, 726 Broadway, New York, NY 10003, USA}
\email{abbywilliams@uchicago.edu}

\author[0000-0001-8764-7103]{Kate Storey-Fisher}
\affiliation{Center for Cosmology and Particle Physics, Department of Physics, New York University, 726 Broadway, New York, NY 10003, USA}
\affiliation{Donostia International Physics Center, Manuel Lardizabal Ibilbidea, 4, 20018 Donostia, Gipuzkoa, Spain}
\affiliation{Kavli Institute for Particle Astrophysics and Cosmology, 452 Lomita Mall, Stanford, CA 94305, USA}
\email{kstoreyf@stanford.edu}

\author[0000-0003-2866-9403]{David W. Hogg}
\affiliation{Center for Cosmology and Particle Physics, Department of Physics, New York University, 726 Broadway, New York, NY 10003, USA}
\affiliation{Center for Computational Astrophysics, Flatiron Institute, 162 Fifth Avenue, New York, NY
10010, USA}
\affiliation{Max Planck Institute for Astronomy, K{\"o}nigstuhl 17, 69117 Heidelberg, Germany}
\email{david.hogg@nyu.edu}

\begin{abstract}\noindent
    There is a reported discrepancy in amplitude between the dipoles measured in the cosmic microwave background and in the distribution of radio- and infrared-selected quasars.
    These dipoles should be consistent if the Universe is isotropic.
    In this work we investigate the dipole in the sky distribution of two all-sky quasar catalogs, \quaia and \catwise, and compare our measurements to the expected value based on the CMB dipole and the quasar population properties.
    We measure the dipole in each sample under two hypotheses:
    The first posits that the quasar dipole has both arbitrary direction and amplitude, while the second posits that it points in the CMB dipole direction with arbitrary amplitude.
    We measure the dipole via both maximum-likelihood and Bayesian forward-modeling approaches and find that the dipole amplitudes are larger than expected under both hypotheses.
    When the model allows arbitrary direction, likelihood maximization gives amplitude tensions of $3.0\sigma$ for \quaia $\g20.0$ and $3.1\sigma$ for \catwise, while the tensions from the Bayesian inference are slightly lower, ranging from $\sim\,$1--3$\sigma$.
    When the direction is fixed to the CMB dipole, the tensions decrease to the $\sim\,$1--2$\sigma$ level for both catalogs and methods.
    Moreover, the measured dipoles are sensitive to the details of our selection function model.
    Given the generally moderate significance of the discrepancy and its dependence on the selection function, we conclude that the dipole in current data sets does not present a significant challenge to cosmic isotropy.
\end{abstract}


\section{Introduction}
\label{sec:intro}
Our peculiar velocity relative to the rest frame of the Universe generates a dipole in the signals measured across the sky.
The CMB exhibits a temperature dipole, taken to be purely kinematic in origin and used to infer a heliocentric velocity of
\begin{equation}
    \label{eq:CMB_velocity}
    v_0 = (369.825\pm 0.070)\,\mathrm{km\, s}^{-1}\ \mathrm{towards}\ (l,b) = (264.021\pm0.009^\circ, 48.253\pm0.004^\circ)
\end{equation}
\citep{planck_2020}.
This velocity is a net vector sum of three relative motions: the Sun around the Milky Way, the Milky Way's motion within the Local Group, and the Local Group's motion relative to the CMB.
The dipole ($\ell=1$) is the dominant CMB anisotropy with fluctuation amplitude $\mathcal{D}\sim 10^{-3}$.
This Doppler boost of the CMB monopole is so well-measured by Planck that its expected modulations of the temperature fluctuations have been detected in higher modes of the CMB spectrum \citep{planck_2014_doppler}.

Under the standard $\Lambda$CDM model, the large-scale structure (LSS) and CMB rest frames should converge; there should be a matching dipole in the observed distribution of matter in the Universe.
The kinematic dipole anisotropy in the number count of LSS tracers should align with the CMB temperature dipole in direction, with its amplitude modified by a prefactor that depends on the properties of the tracer sample.
Two effects contribute to the total dipole: in the direction of our motion, Doppler boosting causes sources to appear brighter, and relativistic aberration causes them to appear closer together.
The widely used formula comes from \citet{ellis_expected_1984} and approximates the expected kinematic dipole in a flux-limited sample of discrete sources as
\begin{equation}
    \label{eq:ellisbaldwin}
    \vec{\mathcal D} \simeq \left[2+x(1+\alpha)\right]\vobs/c
\end{equation}
with $c$ the speed of light, $x$ the number-count slope of the sources at the magnitude limit of the sample, and $\alpha$ the effective spectral index of the sources at the magnitude limit of the sample, defined by an assumed power-law distribution of the source flux density.
The expected dipole from the CMB generates a $\sim$$\,0.5\%$ variation in the mean tracer density across the sky under this model.
There also exists a dipole in the observed integrated flux density per solid angle, but as \citet{darling_universe_2022} points out, this flux dipole in galaxy catalogs likely suffers more from systematics, so this work focuses on the number-count dipole.

Several previous studies found a discrepancy between the dipole measured in the LSS and the CMB expectation, which would break the assumption of cosmic isotropy.
Initial analyses were performed on radio source counts from the 1.4 GHz NRAO VLA Sky Survey (\nvss; \citealt{condon_nrao_1998}).
Early work, such as \citet{blake_detection_2002}, found the radio dipole to be broadly consistent with the expectation from the CMB, though with large uncertainties.
Later work concluded that while the direction of the radio dipole roughly agreed with the CMB dipole, its amplitude was larger than expected.
\citet{singal_large_2011} found a statistically significant ($\sim$$\,3\sigma$) tension in the \nvss dipole, with the measured amplitude four times larger than expected from Eq. \ref{eq:ellisbaldwin}.
A number of other studies in the radio detected a high dipole amplitude \citep{rubart_cosmic_2013, tiwari_dipole_2015, colin_high_2017, bengaly_probing_2018}.
Nevertheless, results remain mixed; for example, \citet{gibelyou_dipoles_2012} also measured a large \nvss dipole amplitude but concluded that it was likely due to unmitigated systematics in the catalog.
\citet{darling_universe_2022} found the radio dipole to be consistent with the CMB expectation in both direction and amplitude using data from the Very Large Array Sky Survey (\textsl{VLASS}; \citealt{lacy_karl_2020}) and the Rapid
Australian Square Kilometre Array Pathfinder Continuum
Survey (\textsl{RACS}; \citealt{mcconnell_rapid_2020}). 
More recent analyses using a range of methods find a high radio dipole amplitude at high significance \citep{wagenveld_cosmic_2023, bohme_overdispersed_2025, oayda_cracking_2027}.

Over the past few years, many investigations have turned to infrared- and optically-selected quasars.
\citet{secrest_test_2021} (hereafter S21) measured the dipole in a sample of IR-selected quasars from \catwisetwentytwenty, a catalog of sources from \wise and \neowise data \citep{marocco_catwise2020_2021}, to be over twice the expected amplitude at $4.9\sigma$ confidence.
Compared to the radio catalogs, as a space-based telescope, \wise is unaffected by ground-based systematics.
S21 fit the dipole using a least-squares estimator; \citet{dam_testing_2023} confirmed the result for the same sample using Bayesian evidence with an even higher confidence of $5.7\sigma$.
A follow-up joint analysis with \catwise and \nvss, catalogs with no shared objects, led to a similar result, a rejection of the null hypothesis with a joint significance of $5.1\sigma$ \citep{secrest_challenge_2022}.
Simulation-based inference approaches to dipole estimation have recently been applied to \catwise; \citet{land-strykowski_simulation-based_2026} still found a high-significance dipole amplitude, and \citet{oayda_wising_2026} found a more modest excess with evidence for unmodeled systematics.

\quaia, a more recent all-sky spectroscopic quasar catalog constructed from the space-based \gaia and \wise surveys, offers a new opportunity to measure the LSS dipole \citep{storey-fisher_quaia_2024}.
The catalog is not independent from the S21 sample, since both rely on infrared observations from \wise.
Nevertheless, \quaia involves different observations, source selection, and systematics and can therefore serve as a check on the dipole measured in S21.
\citet{mittal_cosmic_2024} conducted a Bayesian analysis of the \quaia $\g\le20.0$ sample and found its dipole direction to align with the expectation.
While its amplitude had support for the expected value, larger amplitudes could not be ruled out.
Further, \cite{mittal_cosmic_2025} found generally that Bayesian and least-squares fitting methods agree for sufficient sky coverage.
By contrast, the \quaia dipole measured by \citet{singal_cosmic_2024} pointed in the expected direction but with $3$--$4$ times higher amplitude.
(We note that they chose not to correct the quasar counts by the selection function.)
With a significantly high amplitude reported by several different analyses, across independent samples selected at multiple wavelengths, the question arises whether the dipole tension could indicate a breakdown of the standard cosmological model or whether it stems from analysis techniques or systematic effects in the data.

Recent work has focused on possible sources of systematic bias in previous dipole analyses.
One common measurement approach involves a decomposition of the source density sky map into spherical harmonic modes, with the amplitude of the dipole given by the $\ell=1$ spherical harmonic coefficients.
S21 uses this technique to measure the \catwise dipole via a linear least-squares fit.
\citet{abghari_reassessment_2024} point out that mode-coupling effects induced by the cut sky can cause power in higher angular modes to leak into the dipole ($\ell=1$) mode, inflating the dipole signal.
However, \citet{vonhausegger_clustering_2026} find no evidence for significant power in higher multipoles of the \catwise sample and conclude that mode coupling cannot explain the anomalously high dipole amplitude.
Other studies have reassessed the Ellis-Baldwin dipole approximation, investigating its sensitivity to source redshift evolution \citep{dalang_kinematic_2022, guandalin_theoretical_2023, vonhausegger_expected_2024} and dependence on selection and source properties \citep{dalang_kinematic_2022, bonnefous_kinematic_2026, takeuchi_general_2026}.

Another potential bias is the contribution from local clustering and shot noise to the measured dipole.
\citet{gibelyou_dipoles_2012} point out that our motion relative to the CMB rest frame is not the only dipole signal; in discrete samples, clustering of local sources, as well as Poisson fluctuations in the source counts---shot noise---also contribute to the $\ell=1$ mode of the power spectrum.
Thus the total dipole in a sample is the sum of the kinematic dipole, the clustering dipole, and the shot-noise dipole, of which the latter two can be combined into a single ``local-source'' term.
Many analyses including S21 assume the local-source term to be negligible compared to the kinematic dipole.
However, \citet{cheng_is_2024} found that for the \nvss catalog, the local-source dipole is comparable in amplitude to the kinematic dipole and therefore cannot be neglected when comparing the total measured dipole to the expected kinematic dipole.
They note that \citet{dam_testing_2023} accounted for \catwise's local-source dipole and still found a $5.7\sigma$ discrepancy, so this contribution alone does not explain the tension in the quasar sample.
Other recent analyses also concluded that the local-source term cannot fully account for the large observed dipole \citep{singal_cosmic_2024, rasouli_addressing_2026}; for the \catwise sample, \citet{bashir_catwise2020_2026} found that shot noise and clustering dipoles reduced the significance of the dipole excess but it remained a $\sim$$\,3\sigma$ tension.

In this work, we measure the number-count dipole in the \quaia and \catwise quasar samples and compare each to its expectation: the direction of the CMB dipole with amplitude given by Eq. \ref{eq:ellisbaldwin}.
We test two different hypotheses:
The first hypothesis posits that the LSS dipole is arbitrary in both direction and amplitude.
The second, motivated by the common claim in the literature, posits that the LSS dipole direction agrees with that of the CMB dipole but that its amplitude is larger than expected.
We assess the dipole according to each hypothesis using two approaches:
First, we use the technique employed by S21 and several other works, which measures the dipole by maximizing the likelihood via a least-squares fit to the quasar densities across the sky.
Second, we employ a Bayesian forward-modeling approach to infer the dipole:
We generate mock all-sky quasar density maps with the same selection function as applied to the real data and perform map-level inference via an Approximate Bayesian Computation (ABC) scheme to estimate the parameter posteriors.
This approach is designed to avoid potential mode-coupling effects, and the posterior widths, which respond to the data, provide another handle on the dipole uncertainties.
By investigating multiple datasets under both hypotheses and different statistical methodologies, we aim to disentangle possible explanations for the discrepant dipole.

This paper is organized as follows.
Section \ref{sec:data} describes the construction of the all-sky samples from \quaia and \catwise.
Section \ref{sec:dipole_theory} discusses the theoretical number-count dipole and the expected dipole amplitude in the \catwise and \quaia catalogs under the Ellis-Baldwin approximation.
In Section \ref{sec:dipole_measurement} we present the two measurement approaches and validation using mock data.
Section \ref{sec:results} details the dipole results with these two approaches, under the free-direction hypothesis in Section \ref{sec:free-dir_results} and under the fixed-direction hypothesis in Section \ref{sec:fixed-dir_results}.
Finally, we discuss these results, their implications, and our conclusions in Section \ref{sec:discussion}.

\section{The all-sky quasar samples}
\label{sec:data}

Here we describe the construction of our samples from two all-sky quasar catalogs, \quaia and \catwise.

\subsection{The Quaia Quasar Sample}
\label{sec:quaia}
\begin{figure}
    \centering
    \includegraphics[width=\linewidth]{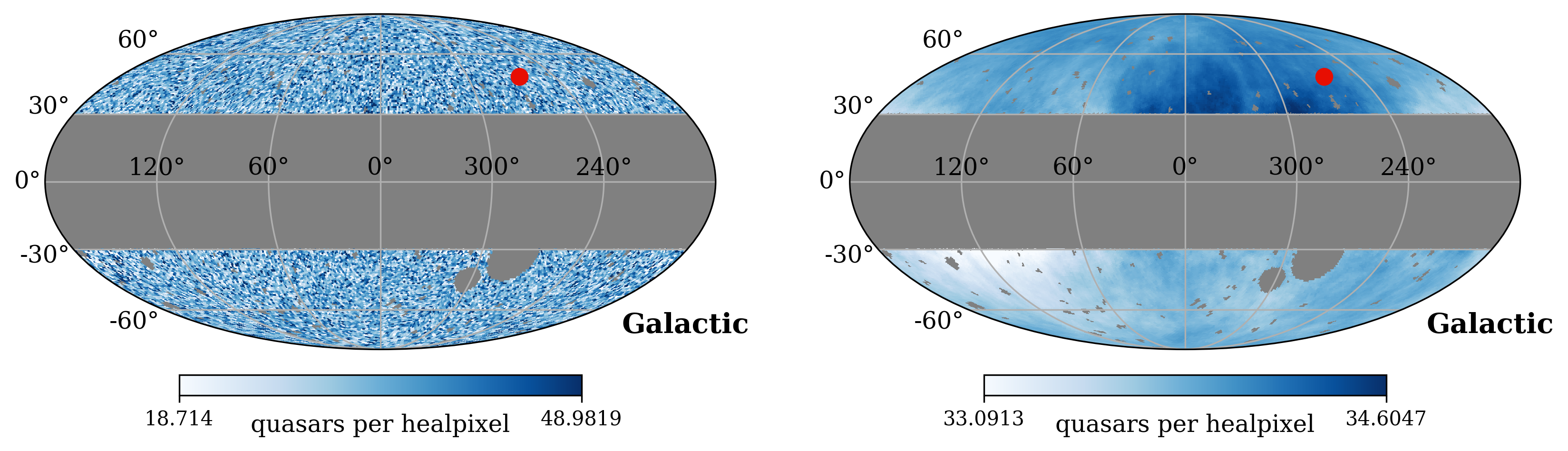}
    \caption{Healpix density maps ($\nside=64$) of the \quaia $\g20.0$ sample in galactic coordinates using a Mollweide projection. The fiducial sample uses a $|b|>30^\circ$ plane cut as well as smaller masked regions to reduce contamination from spurious sources. The red dot marks the expected direction, that of the CMB dipole. \textit{Left:} Source counts in each healpixel corrected using our fiducial \quaia $\g20.0$ selection function. The color bar spans the monopole $\pm$ twice the standard deviation of the map. \textit{Right:} Source counts smoothed to 1 steradian, with the color bar centered at the monopole. The dipole is visible in the smoothed map and broadly aligns with the CMB dipole direction.}
    \label{fig:quaia_map}
\end{figure}

The \gaia-\unwise Quasar Catalog, or \quaia, is an all-sky spectroscopic catalog constructed from quasar candidates in \gaia DR3 and infrared observations from \wise \citep{storey-fisher_quaia_2024}. 
In particular, it uses the \unwise reprocessing of the WISE data \citep{lang_unwise_2014}.
\quaia spans the largest comoving volume of any existing quasar catalog, making it especially well-suited for large-scale cosmological measurements.
The $\g\le 20.0$ catalog has 530,364 sources after a fiducial $|b|>30^\circ$ latitude cut, shown in Figure \ref{fig:quaia_map}; the full but less pure $\g\le 20.5$ catalog contains 881,146 sources after the latitude cut.
We investigate the dipole in both \quaia catalogs but choose the cleaner $\g\le 20.0$ (hereafter \quaia $\g20.0$) as the fiducial sample due to the sensitivity of the number-count dipole to spurious sources.

We turn each source catalog into a Healpix density map \citep{gorski_healpix_2005} with resolution $\nside=64$ before applying a mask and correcting the source counts with the relevant selection function (see Section \ref{sec:masks_and_selfuncs}).
Figure \ref{fig:quaia_map} shows the completeness-corrected fiducial \quaia $\g20.0$ sample, both at the full $\nside=64$ resolution and with the source counts smoothed to 1 steradian, which renders the large-scale density trends visible by eye.

\subsection{The CatWISE2020 Quasar Sample}
\label{sec:catwise}
\begin{figure}
    \centering
    \includegraphics[width=\linewidth]{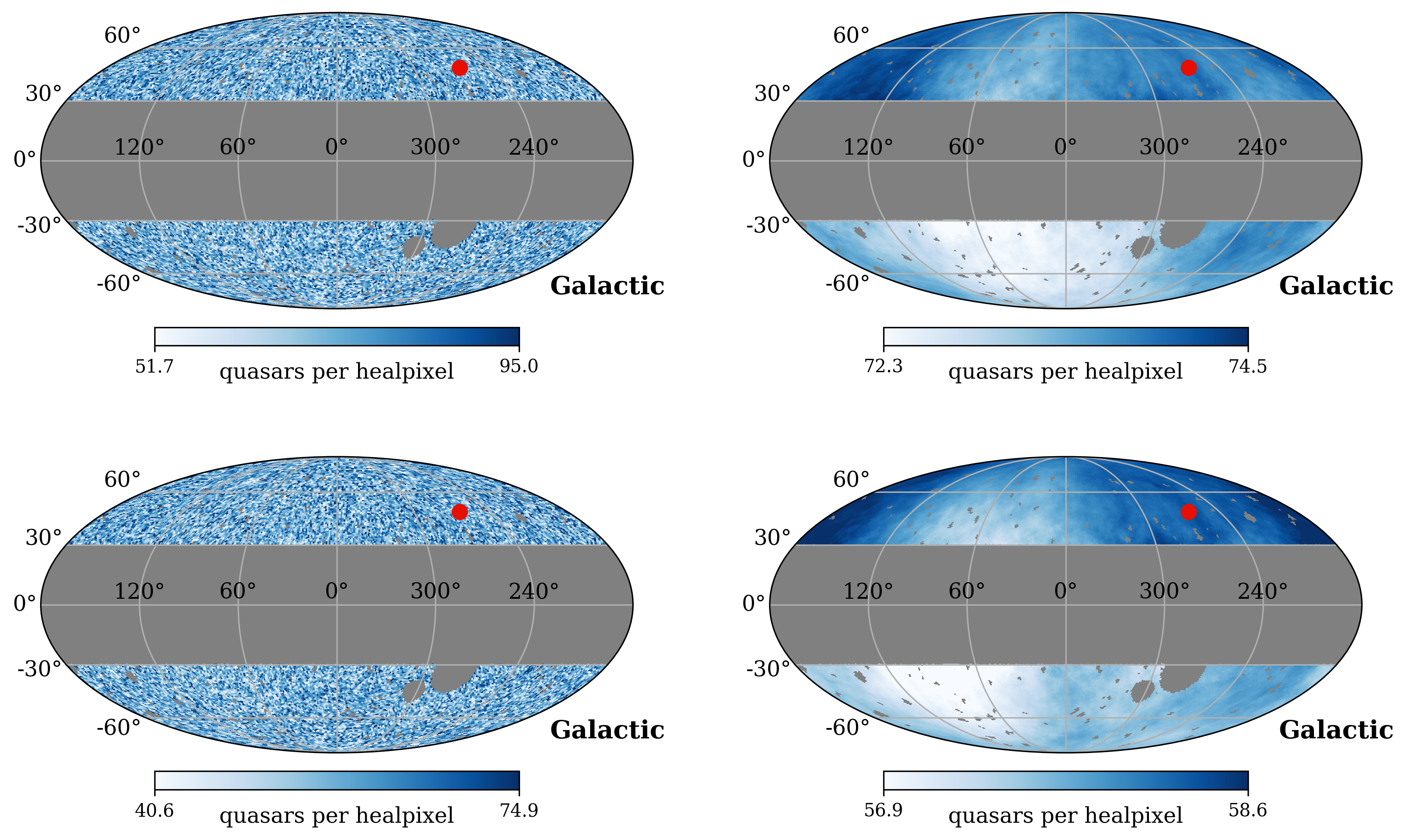}
    \caption{Same as Figure \ref{fig:quaia_map} for the \catwisetwentytwenty sample. \textit{Top:} Counts corrected using our fiducial \catwise selection function. \textit{Bottom:} Counts corrected for the density trend in absolute ecliptic latitude, following S21.}
    \label{fig:S21_map}
\end{figure}

The S21 quasar sample was constructed from \catwisetwentytwenty, an all-sky infrared catalog constructed from \wise and \neowise \citep{marocco_catwise2020_2021, wright_wide-field_2010, mainzer_initial_2014}.
The number-count dipole was measured from a final sample of 1,355,352 quasars, shown in Figure \ref{fig:S21_map}.

We construct the sample using the same procedure as S21.
First, a color cut of $\w 1-\w 2\ge 0.8$ in the \catwisetwentytwenty source catalog selects for AGNs \citep{stern_mid-infrared_2012}.
The W1 and W2 magnitudes are corrected for galactic reddening using the \citet{planck_2014} dust map and extinction coefficients from \citet{wang_optical_2019} (Table 3): total-to-selective extinction ratio $R_V=3.1$, and for the \wise bands, relative extinction ratios $R\w 1=0.039\pm 0.004$ and $R\w 2=0.026\pm 0.004$.
Next, we make the magnitude cut $9\leq\w 1\leq 16.4$. According to S21, by $\w 1=16.4$ source density becomes uneven due to \wise's ecliptic scan pattern, and $\w 1=9$ was selected as a lower bound to avoid potential saturation.

As with the \quaia catalog, the remaining sources are binned into a Healpix density map with $\nside=64$ before masking and applying the selection function.
Figure \ref{fig:S21_map} shows the completeness-corrected fiducial \catwise sample.

\subsection{Masks and Selection Functions}
\label{sec:masks_and_selfuncs}

We adopt the masking procedure used in S21 and apply it to all \quaia and \catwise samples.
In order to reduce contamination from stars and dust, the mask excludes sources within $|b|=30^\circ$ of the galactic plane.
To minimize spurious sources, it also excludes several smaller regions: the LMC and SMC, bright galaxies from 2MASS, bright artifacts from \wise, and other areas of low completeness.
The resulting $\nside=64$ binary mask is applied to each quasar sample before any dipole analyses.

In addition to the binary mask, we model each sample's selection function, which estimates the completeness in each pixel relative to the predicted number of quasars that would be observed in the absence of selection effects.
To model the selection function, \cite{storey-fisher_quaia_2024} use a Gaussian process to fit Healpix maps (at resolution $\nside=64$) of relevant systematics templates to the source counts in each healpixel.
The systematics templates for \quaia are dust extinction, \gaia and \unwise source density, and those missions' scanning laws.
In this work, we generate an updated selection function with the addition of a zodiacal light template.
We apply the same procedure to \catwise, using the \unwise source density, \wise scanning law, dust extinction, and zodiacal light as the templates.
To correct the observed counts by the selection function, we divide the counts by the relative completeness in each pixel.

To construct the zodiacal light templates, we use the Astropy-affiliated package \texttt{ZodiPy} \citep{san_zodipy_2024}, which implements the \citet{kelsall_cobe_1998} model from DIRBE, modified with zodiacal emission data from \citet{planck_2014_zodi}.
The model outputs the zodiacal light brightness at a given pointing, instrument wavelength, observation time, and observer position.
To generate templates for each quasar sample, the model computes the brightness at the relevant observing wavelengths and sky positions on a grid of times throughout the year.
The mean of these maps gives a single full-sky, time-averaged template map.
For the wavelengths, \wise observes in bands $\w1$ (3.4 $\mu$m) and $\w2$ (4.6 $\mu$m).
Its pointings are always $\sim\,$$90^\circ$ from the Sun, so at each observing time, only solar elongation angles in the range $88^\circ\le\varepsilon\le 92^\circ$ enter into the calculation.
For the \gaia $\g$ band, we call the model at $1.25\,\mu$m, the minimum wavelength in the DIRBE model.
The selection function only depends on the spatial structure of the zodiacal light, which is fairly wavelength-independent in the optical and near-IR regime \citep{tsumura_observations_2010}, so though the \gaia $\g$ band spans a broad range ($330$--$1050$ nm; \citealt{weiler_revised_2018}), the model called at $1.25\,\mu$m should be a reasonable approximation.
The relevant range of solar elongation angles for \gaia is $45^\circ\le\varepsilon\le 135^\circ$ \citep{tanga_gaia_2023, gaia_2016}.
We use all three wavelengths for the templates for the \quaia sample since it combines data from \gaia and \wise, and we use both \wise wavelengths for the \catwise templates.

\begin{figure}
    \centering
    \includegraphics[width=\linewidth]{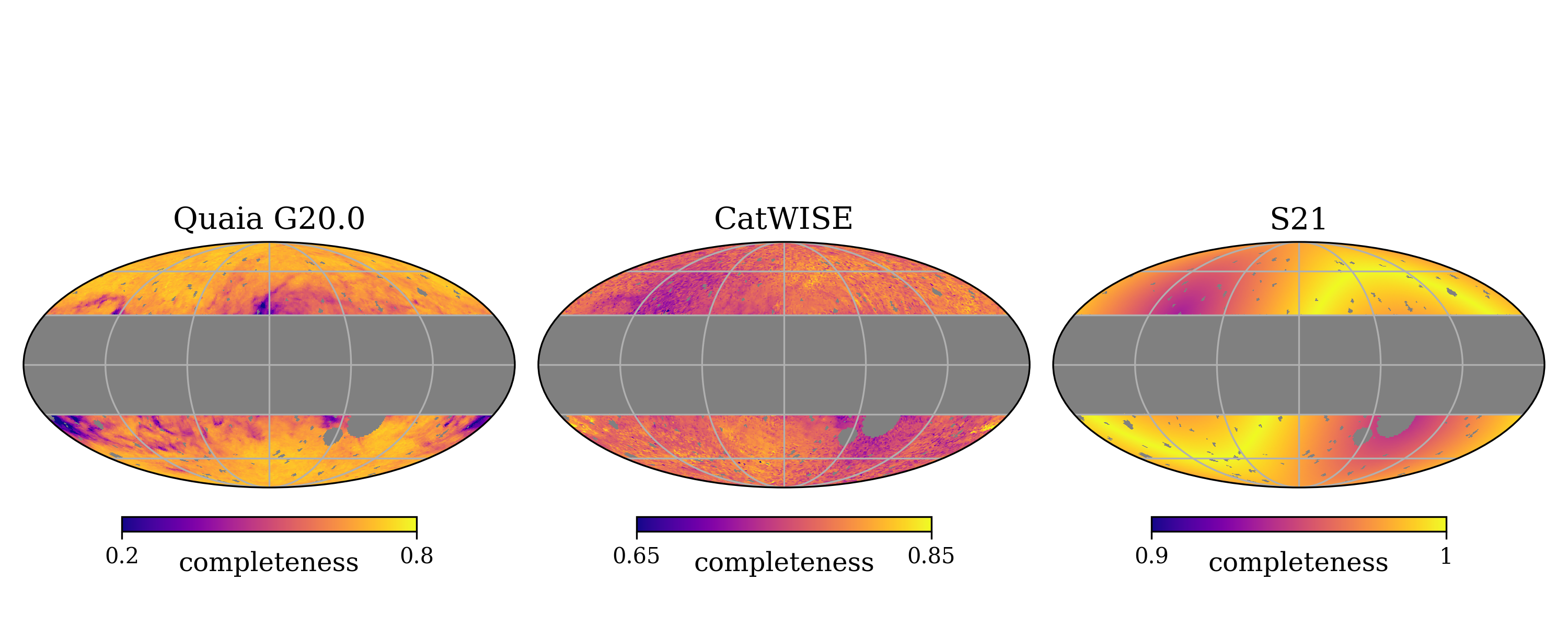}
    \caption{Fiducial selection function maps ($\nside=64$) for the \quaia $\g20.0$ (\textit{left}) and \catwisetwentytwenty (\textit{center} and \textit{right}) quasar catalogs, including the binary masks. \textit{Left:} The \quaia $\g20.0$ selection function modeled using a Gaussian process. \textit{Center:} Completeness correction for the \catwise source density trend with ecliptic latitude noted by S21. \textit{Right:} The \catwise selection function modeled using a Gaussian process. Note that the ecliptic latitude trend, fit manually in the center map, is captured naturally in the fit to the systematics templates.}
    \label{fig:selfuncs}
\end{figure}

S21 noticed a mild ($\sim$$\,4\%$) inverse linear trend in \catwise source density with absolute ecliptic latitude.
Assuming that there is no true correlation between source density and ecliptic latitude (i.e., that the observed trend is a systematic), they fit a slope to the absolute sine of ecliptic latitude and correct the source counts by this slope.
We perform this correction when replicating S21's dipole measurement.
However, we choose our new selection function map as the fiducial map in the analyses since it is based on physically motivated templates and removes most of the ecliptic latitude dependence; the residual density trend, refit after applying the selection function, is $\sim$$\,0.8\%$.
Figure \ref{fig:selfuncs} shows the fiducial \quaia and \catwise selection function maps, as well as the ecliptic latitude density correction for \catwise.

\section{The number-count dipole}
\label{sec:dipole_theory}

Under the kinematic interpretation of the dipole, both the CMB and matter dipole anisotropies are caused by our proper motion with respect to the CMB rest frame, the frame in which the CMB is maximally isotropic.
Therefore the expected direction of the matter dipole is the same as the CMB dipole (Eq. \ref{eq:CMB_velocity}).
The expected amplitude of the matter dipole depends on the velocity $\vobs$ of the observer and the properties of the sources in the sample.

Eq. \ref{eq:ellisbaldwin} gives the expected dipole amplitude for a flux-limited sample.
The factor in front of our peculiar velocity $\vobs$ results from two special relativistic effects: there is an aberration effect causing sources in direction $\hat{v}_0$ to appear closer together, and there is a Doppler shift causing sources in direction $\hat{v}_0$ to appear brighter.
These effects result in dependencies on the slope of the number of sources at the magnitude limit of the sample as well as the effective spectral index of the sample.
As described in \citet{ellis_expected_1984}, both of these effects come in at roughly order unity.

\begin{figure}
    \centering
    \includegraphics[width=\linewidth]{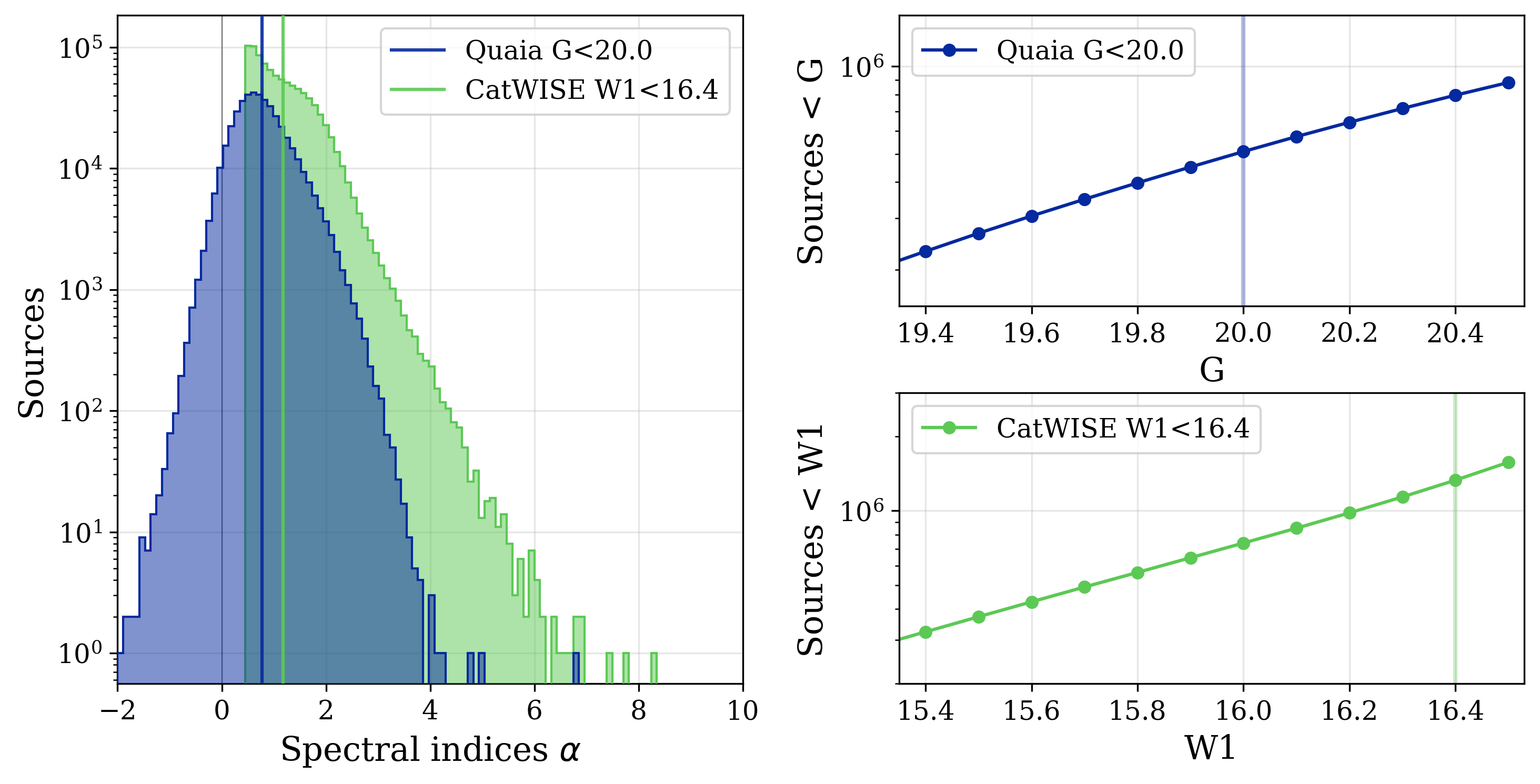}
    \caption{The source distributions used to calculate the spectral indices $\alpha$ and number-count slope $x$ for the expected dipole amplitude for the \quaia and \catwise fiducial samples. \textit{Left:} Histogram of the spectral indices $\alpha$ calculated for each source near the magnitude limit in the \quaia (blue) and \catwise (green) fiducial samples. The vertical lines indicate the mean ($\bar\alpha=0.77$ and 1.18, respectively), which is taken as the effective value and used in Eq. \ref{eq:ellisbaldwin}. Note the sharp minimum cutoff in \catwise due to the $\w1-\w2$ color cut made when constructing the sample. \textit{Right:} Number of sources as a function of the magnitude limit in the \quaia (top) and \catwise (bottom) samples. The slope of the curve ($x=1.31$ and 1.76, respectively) at the magnitude limit of the fiducial sample, indicated by the vertical lines, is the number-count slope used in Eq. \ref{eq:ellisbaldwin}.}
    \label{fig:alphas_xs}
\end{figure}

To calculate $\alpha$, we take the common assumption that the flux density of each source follows a power law, $S_\nu(\nu)\sim\nu^{-\alpha}$, with $\nu$ the frequency.
We can estimate $\alpha$ for any source with flux measurements at two or more frequencies.
If we have magnitudes of the source in two spectral bands, $m_1$ and $m_2$ in the AB system, from the definition of magnitude they are related to flux by
\begin{equation}
    (m_1-m_2)_\mathrm{AB}=-2.5\,(\log S_{\nu,m_1}-\log S_{\nu,m_2}) ~,
\end{equation}
where $S_{\nu,m_i}$ is the flux density (units of $\mathrm{W}\,\mathrm{m}^{-2}\,\mathrm{Hz}^{-1}$) in spectral band $m_i$.
Since magnitudes in the AB system are defined relative to a source with a flat spectrum in frequency, $S_\nu=$ constant, $\alpha$ can be computed from the slope of the AB magnitudes:
\begin{equation}
    \alpha = -\frac{\dd\log S_\nu}{\dd\log\nu} \approx -\frac{\log S_{\nu,m_1}-\log S_{\nu,m_2}}{\log\left(\nu_{m_1}/\nu_{m_2}\right)} = \frac{1}{2.5}\frac{(m_1-m_2)_{\mathrm{AB}}}{\log\lambda_{m_2} -\log\lambda_{m_1}} ~,
\end{equation}
where $\lambda$ is the wavelength, $\lambda=c/\nu$.
Both \gaia and \wise report magnitudes in the Vega system, so we convert to AB magnitudes using the photometric zeropoints in each band ($\mathrm{BP}-\mathrm{RP}$ and $\w1-\w2$).
The $\alpha$ distributions for both samples are shown in Figure \ref{fig:alphas_xs}.
We take the effective spectral index $\alpha_\mathrm{eff}$ to be the mean $\alpha$ of sources near the flux limit, $\g=20.0$ for \quaia $\g20.0$ and $\w1=16.4$ for \catwise.
We use only sources within 0.5 mag of the flux limit and check that the computed $\alpha_\mathrm{eff}$ is robust to different tolerance choices (down to 0.1 mag).
For \quaia, this is $\alpha_\mathrm{eff}=0.769$, while for \catwise, the mean is $\alpha_\mathrm{eff}=1.175$.

The number-count slope $x$ is
\begin{equation}
    x \equiv -\left.\frac{\dd\ln N(>S_\nu)}{\dd\ln S_\nu}\right|_{S_\mathrm{min}} ~,
\end{equation}
with $S_\nu$ the flux density, $N(>S_\nu)$ the number of sources above a given flux density limit, and $S_\mathrm{min}$ the flux-density limit of the sample.
As we travel in direction $\hat v_0$, the Doppler shift causes sources in that direction whose flux at rest would be barely fainter than $S_\mathrm{min}$ to increase to brighter than $S_\mathrm{min}$ such that we observe them; we thus see more sources in the direction of our motion and fewer sources in the opposite direction, which results in a dipole in the source counts.
A linear fit to counts in the two bins on either side of the counts at $S_\mathrm{min}$ returns the best-fit slope $x$.
For \catwise, the number-count slope at the fiducial magnitude limit $\w 1=16.4$ is $x=1.76$. 
For \quaia, the number-count slope at the fiducial magnitude limit $\g =20.0$ is $x=1.31$. 
Note that for \quaia $\g20.5$, we have access to the parent catalog with magnitudes out to $\g=20.6$, which we use to calculate the slope at $\g=20.5$.

The number-count slope and spectral index for the fiducial \quaia and \catwise samples are shown in Figure \ref{fig:alphas_xs}.
From Eq. \ref{eq:ellisbaldwin}, with the velocity inferred from the CMB dipole (Eq. \ref{eq:CMB_velocity}) the expected dipole amplitude in the \catwise sample is $\dipamp\sim 0.0072$.
For \quaia, the expected dipole amplitude in the fiducial sample is $\dipamp\sim 0.0053$.
The number-count slope, effective spectral index, and expected dipole amplitude for each quasar sample are listed in Table \ref{tab:expected_dipole}.

\begin{deluxetable}{lccc}
\renewcommand{\arraystretch}{1.2}
\tablecaption{Expected kinematic dipole amplitude for each sample from the Ellis-Baldwin approximation. The fiducial samples are in bold. The number-count slope $x$ and effective spectral index $\alpha_\mathrm{eff}$ are calculated from the sources near the magnitude limit remaining in the sample after masking. The expected direction of the kinematic dipole for all samples is the CMB dipole direction, $(l,b)=(264.0^\circ, 48.3^\circ)$.\label{tab:expected_dipole}}
\tablehead{
\multicolumn{1}{l}{Sample} & \colhead{$x$} & \colhead{$\alpha_\mathrm{eff}$} & \colhead{Expected $\dipamp$}
}
\startdata
\textbf{\quaia} $\bm{\g20.0}$& \textbf{1.31}&   \textbf{0.769}&   \textbf{0.0053}\\
\quaia $\g20.5$& 1.05&   0.769&   0.0047\\
\hline
\textbf{\catwise} &   \textbf{1.76}&  \textbf{1.18}&   \textbf{0.0072}\\
\enddata
\end{deluxetable}

\section{Dipole measurement}
\label{sec:dipole_measurement}

\subsection{Definitions}
\label{sec:dipole_model}
Let $N_i$ be the observed number of quasars in the $i$th healpixel and $c_i$ the completeness in that pixel from the selection function (Section~\ref{sec:masks_and_selfuncs}).
The completeness-corrected count is $n_i=N_i/c_i$, and the overdensity is
\begin{equation}
\label{eq:overdensity}
    \delta_i = \frac{n_i}{\bar n}-1
\end{equation}
where $\bar n$ is the mean completeness-corrected count over the unmasked pixels.
By construction, the overdensity map has zero mean, and the dipole appears as a fractional modulation of the source density.

\begin{figure}
    \centering
    \includegraphics[width=\linewidth]{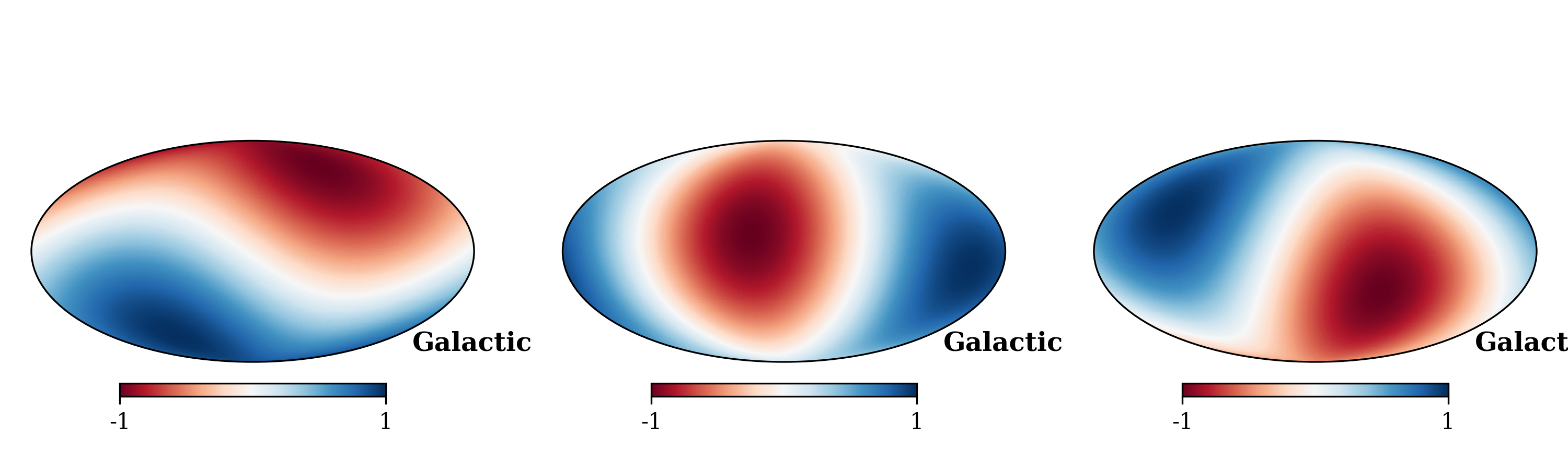}
    \caption{The three orthogonal dipole templates, $D_j(\theta,\phi)$, in Galactic coordinates using a Mollweide projection, used in the least-squares fit to measure the dipole vector $\dipvec$ in the quasar catalogs.}
    \label{fig:dipole_templates}
\end{figure}

To first order in $v_0/c$, the kinematic dipole modulates the overdensity in direction $\hat n$ on the sky as
\begin{equation}
\label{eq:dipole_dot}
    \delta'(\hat n) = \dipvec\cdot\hat n = \sum_{j=1}^3 d_jD_j(\hat n)
\end{equation}
where $\vec{\mathcal D} \equiv (d_1, d_2, d_3)$ is the dimensionless dipole vector and the three orthogonal dipole templates $D_j(\hat n) = \hat n\cdot\hat e_j$ are the Cartesian components of the unit vector toward each pixel, shown in Figure~\ref{fig:dipole_templates}.
The dipole amplitude is
\begin{equation}
    \dipamp\equiv |\vec{\mathcal D}| = \sqrt{d_1^2 + d_2^2 + d_3^2}
\end{equation}
which is the quantity predicted by Eq.~\ref{eq:ellisbaldwin}.
Its direction is $\hat{\mathcal D}=\dipvec/\dipamp$.
In the absence of noise, a pure kinematic dipole would produce a map that varies from $-\dipamp$ in the direction opposite our motion to $+\dipamp$ towards it. 

\subsection{Maximum likelihood estimation (MLE)}
\label{sec:MLE_method}

The most straightforward way to measure the dipole involves likelihood maximization via a least-squares fit to a monopole and the three orthogonal dipole templates (Figure \ref{fig:dipole_templates}).
Assuming a monopole plus dipole anisotropy, the overdensity in the $i$th unmasked healpixel is
\begin{equation}
    \delta'(\hat n_i) = \delta_0 + \dipvec\cdot\hat n_i = \delta_0 + \sum_{j=1}^3 d_j\,\mathcal D_j(\hat n_i)
\end{equation}
so the four free parameters are
\begin{equation}
    \vec{\theta} = \begin{bmatrix}
           \delta_0 \\ d_1 \\ d_2 \\ d_3
         \end{bmatrix} .
\end{equation}
Although the overdensity map has zero mean over the unmasked pixels by construction, the dipole templates are not orthogonal to a constant on the masked sky.
We therefore fit for the offset $\delta_0$ (which should be consistent with zero) so that errors in the estimate of $\bar n$ do not bias the dipole components.

With Poisson shot noise, the observed count $N_i$ has expectation and variance $\bar n\,c_i$.
The completeness-corrected overdensity (Eq.~\ref{eq:overdensity}) has variance
\begin{equation}
    \sigma_i^2 = \frac{1}{\bar n\,c_i} .
\end{equation}
With $\sim$$\,20$ ($50$) quasars per pixel in the fiducial \quaia (\catwise) samples, the Poisson noise is approximately Gaussian, so the log likelihood (up to a constant) is $-\chi^2/2$ where
\begin{equation}
    \chi^2 = \sum_i^N \frac{\left[\delta_i - \delta'(\hat n_i)\right]^2}{\sigma_i^2}
\end{equation}
with $N$ the number of unmasked pixels.
The values of $\vec\theta$ that minimize $\chi^2$ are given by
\begin{equation}
\label{eq:theta_lstsq}
    \vec\theta = \left[\bm{A}^\top\,\bm{C}^{-1}\bm{A} \right]^{-1}\left[\bm{A}^\top\,\bm{C}^{-1}\,\bm{Y}\right]
\end{equation}
where $\bm{A}$ is an $N\times 4$ design matrix whose first column contains ones and whose last three columns contain the orthogonal dipole templates $D_j(\hat n_i)$ evaluated in each pixel, $\bm{Y}$ is the $N\times 1$ vector of observed overdensities $\delta_i$, and $\bm{C}=\mathrm{diag}(\sigma_1^2,\ldots,\sigma_N^2)$ is the noise covariance.
S21 measures the dipole in the \catwisetwentytwenty sample (Figure \ref{fig:S21_map}) using the \texttt{healpy.fit\_dipole()} function, which performs this fit assuming the identity matrix for $\bm{C}^{-1}$ rather than weighting by the completeness in each pixel.

For an unbiased estimator, the variance tensor (covariance) $\bm\Sigma_{\vec\theta}$ for the best-fit parameters $\vec\theta$ is bounded from below by the inverse of the Fisher matrix $\bm{F}^{-1}$, where $\bm{F}\equiv\bm{A}^\top\,\bm{C}^{-1}\bm{A}$; this is the Cram\'er-Rao bound \citep{rao_information_1945, cramer_mathematical_1946}.
For a linear model with Gaussian noise of known covariance $\bm C$, the least-squares estimator saturates the bound, such that $\bm\Sigma_{\vec\theta}=\bm F^{-1}$ \citep{tegmark_karhunen-loeve_1997}.
This holds only if the model and uncertainties $\bm{C}$ correctly describe the data.
If they do not, such as from mode coupling due to the mask or other unmodeled structure like residual systematics, then there will be correlated noise.
In such cases the estimator may be biased and $\bm F^{-1}$ would understate the true variance.
The MLE error bars should therefore be regarded as lower limits on the true uncertainty.

We propagate $\bm\Sigma_{\vec\theta}$ to the dipole amplitude and direction to first order using the $3\times 3$ dipole block $\bm\Sigma_{\dipvec}$, which marginalizes over the offset $\delta_0$.
The amplitude uncertainty is $\sigma_{\mathcal D}^2 = \hat{\mathcal D}^\top\bm\Sigma_{\dipvec} \hat{\mathcal D}$, and the direction covariance is
\begin{equation}
    \bm\Sigma_{\hat{\mathcal D}} = \frac{1}{\mathcal D^2}\bm P\bm\Sigma_{\dipvec}\bm P\ ,\quad \bm P = \bm I - \hat{\mathcal D}\hat{\mathcal D}^\top
\end{equation}
where $\bm P$ projects onto the plane tangent to the sky at $\hat{\mathcal D}$.
Both are invariant under rotations of the coordinate frame.
As a conservative error region, we use a circle of radius $r_{68}\approx 1.51\sqrt{\lambda_\mathrm{max}}$, where $\lambda_\mathrm{max}$ is the largest eigenvalue of $\bm\Sigma_{\hat{\mathcal D}}$, which encloses at least $68\%$ of the probability.
Like the component uncertainties, these regions assume a linearized, correctly specified model and should be regarded as lower limits.

\subsection{Bayesian forward-modeling approach}
\label{sec:BFM_method}

In addition to the maximum-likelihood estimator, we also use a Bayesian forward-modeling approach to perform inference at the map level, learning posterior probability distributions over the dipole amplitude and direction in the quasar catalogs.
In particular, we employ Approximate Bayesian Computation (ABC), a likelihood-free parameter inference method, implemented using the \texttt{pyABC} package \citep{schalte_pyabc_2022}.
\texttt{pyABC} uses a sequential Monte Carlo (SMC) scheme to iteratively update the posterior probability distribution.
The primary requirements for ABC-SMC are an executable forward-process model, a prior distribution for each parameter, a choice of summary statistic and distance metric, and a few hyperparameters.
See \citet{blum_approximate_2010} for a more detailed overview of ABC inference methods.

The model contains three free parameters, the dipole amplitude $\dipamp$ and direction on the sky $(\theta,\phi)$, and assumes that the quasar distribution is isotropic in all modes except the dipole.
The expected quasar density in the $i$th healpixel is
\begin{equation}
\label{eq:expected_density}
    \lambda_i = \left[1 + \mathcal{D}_\mathrm{k}(\hat n_i)\right]\bar n
\end{equation}
with $\mathcal{D}_\mathrm{k}(\hat n_i)$ the kinematic dipole contribution to the overdensity.
$\bar n$ is the mean number of quasars in the completeness-corrected unmasked pixels, which determines the level of shot noise in the mock map.

\begin{figure}
    \centering
    \includegraphics[width=\linewidth]{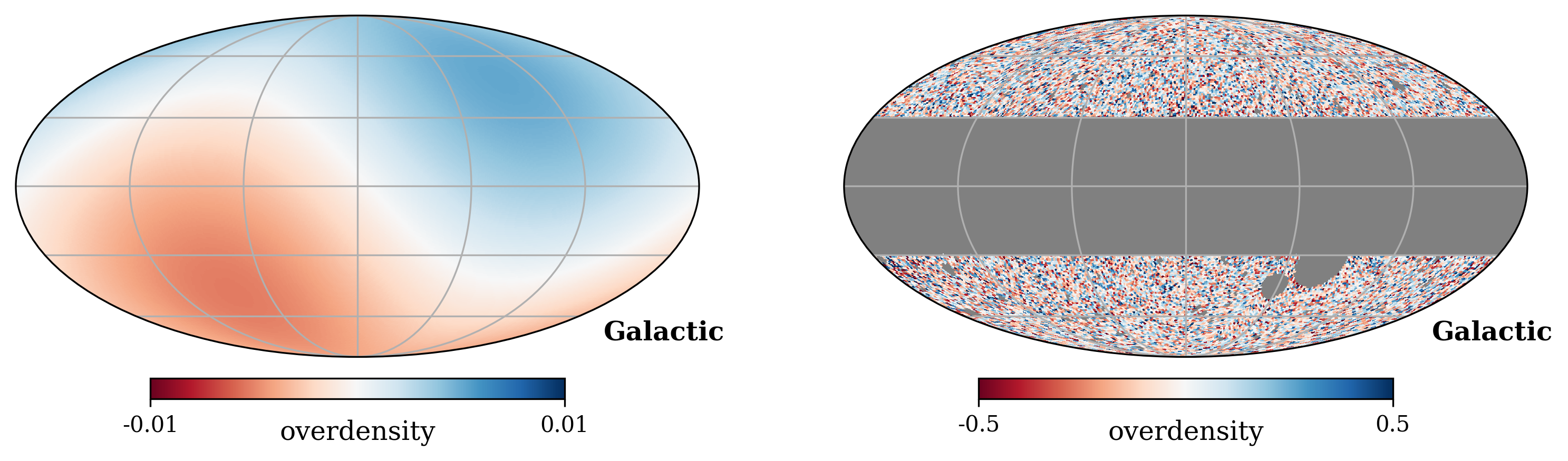}
    \caption{Example mock \quaia $\g20.0$-like quasar overdensity map constructed using our forward model, in Galactic coordinates. \textit{Left:} Kinematic dipole in the CMB dipole direction with expected amplitude $\dipamp=0.0052$ from the Ellis-Baldwin formula (Eq. \ref{eq:ellisbaldwin}). \textit{Right:} Final mock overdensity map: the kinematic dipole overdensity map, masked and Poisson-sampled to include shot noise.}
    \label{fig:example_mock}
\end{figure}

To incorporate selection effects and shot noise, we draw the final quasar count in the $i$th pixel from a Poisson distribution with expectation $\lambda_i\,c_i$, with $c_i$ the completeness from the selection function (Section~\ref{sec:masks_and_selfuncs}).
Finally, the counts are converted to overdensities.
An example mock generated using this model is shown in Figure \ref{fig:example_mock}.

The total dipole in the map is the sum of the kinematic and shot noise dipoles:
\begin{equation}
    \vec{\mathcal{D}}_\mathrm{tot}=\vec{\mathcal{D}}_\mathrm{k} + \vec{\mathcal{D}}_\mathrm{SN}
\end{equation}
Note that while $\vec{\mathcal{D}}_\mathrm{k}$ is determined by the parameters, $\vec{\mathcal{D}}_\mathrm{SN}$ depends on stochastic Poisson fluctuations.

To infer the dipole, ABC calls the model many times, each time with the parameters sampled at random from the prior.
The goal is to accept mocks that look like the data and reject the others, keeping track of the values of the parameters used to generate the accepted mocks.
Quantitatively, for ABC, this means condensing each mock into a summary statistic, then comparing the summary statistics of the mock and the observed data via a chosen distance metric.
The procedure generates the mock quasar maps at $\nside=64$, and the summary statistic is the overdensity map downgraded to $\nside=2$, which corresponds to an angular resolution of $29.3^\circ$.
Since the $\ell=1$ mode is so large, structure on small angular scales provides no information about the cosmic dipole.
Moreover, ABC suffers from the well-known ``curse of dimensionality'' whereby the acceptance rate at a fixed tolerance drops sharply with the dimension of the summary statistic, so achieving an accurate posterior with finite simulations becomes impractical \citep{prangle_summary_2018}.
From a Fisher information calculation, we choose $\nside=2$ as the optimal resolution for the dipole inference, accounting for the size of the mask.
See Appendix \ref{appendix:nside_dg} for details.

The distance metric is the Euclidean distance between the mock map and the observed data map,
\begin{equation}
    \Delta = |\vec d_\mathrm{sim}(\vec\theta_m)-\vec d_\mathrm{data}|
\end{equation}
where each $\vec d$ is a $\npix$-vector of the quasar overdensity in each downgraded healpixel, and $\vec\theta=\{\dipamp, \cos\theta, \phi\}$ are the parameters used to generate mock $m$.
The mock is accepted if $\Delta$ is below some acceptance threshold $\epsilon$, and rejected otherwise.
We use \texttt{pyABC}'s quantile-based acceptance threshold, where each generation's $\epsilon$ shrinks to the middle $50\%$ of the weighted distances accepted in the previous generation.

The main hyperparameters in the ABC procedure are the number of accepted samples per generation and the maximum number of generations.
A calibration run determines the initial acceptance threshold $\epsilon$.
Each generation, the accepted samples from the previous generation are perturbed via importance sampling, and the posterior probability distributions and acceptance thresholds are updated.
A generation runs until the desired number of accepted samples have been generated.
The final posterior probability distribution is the weighted distribution of parameters used to generate the final generation of accepted mocks.

We assume a flat prior on the dipole amplitude from 0 to 8 times the expectation (Eq.~\ref{eq:ellisbaldwin}) and a flat prior in $\cos\theta$ and $\phi$, so the dipole has no preferred direction.
We require 500 accepted samples per generation and run for 15 generations.
Diagnostic tests indicate that the posteriors are converged at these values; they do not change significantly with more generations or accepted samples per generation.

\subsection{Fixed-direction hypothesis}
\label{sec:fixed-dir}
Motivated by the claim in the literature that the LSS dipole has higher-than-expected amplitude but roughly points in the CMB dipole direction, we apply our two measurement approaches to a second hypothesis which fixes the quasar dipole direction to its expectation.
In this case, the only free parameters are the dipole amplitude $\dipamp$ and the monopole $\bar n$.

One way to read this claim is as a classic hypothesis test between two ``nested'' hypotheses.
The first of these nested hypotheses is $H0$ (the null), which is that the dipole in the quasar sample matches the kinematic expectation from the CMB.
The second of these is $H1$, which is that the dipole has a larger amplitude by a factor of $q$ than the kinematic expectation but the same direction.
When comparing two simple hypotheses, the most powerful test at a given significance level in frequentist statistics is the likelihood ratio test (this is the Neyman-Pearson lemma; \citealt{np}).
The likelihood ratio test cannot only be used to choose between the hypotheses but also delivers a quantitative frequentist confidence level (in terms of a $p$-value or a number-of-sigmas level).

In detail, the likelihood ratio test is the likelihood of $H1$, evaluated at the best-fit value of the factor $q$, divided by the likelihood of $H0$, which has no free parameters.
We execute this test in the log, such that
\begin{align}
\label{eq:Q}
    Q &= \ln p(\bm{Y}\,|\,\hat{q}, H1) - \ln p(\bm{Y}\,|\,H0) \\
    \hat{q} &= \argmax_q\left\{ \ln p(\bm{Y}\,|\,q, H1) \right\} ~,
\end{align}
where $\bm{Y}$ stands in for all the data, and $\hat{q}$ is the maximum-likelihood value for $q$.
Given that the hypotheses are nested, $Q\geq 0$.
This is the most straightforward method for comparing two nested hypotheses and directly delivers a sigma level or $p$-value at which the null is ruled out.
The likelihood ratio test is equivalent to the MLE approach with Eq.~\ref{eq:theta_lstsq} for parameters $\vec\theta =\{\delta_0,\dipamp\}$.
In this fixed-direction case, the design matrix $\bm A$ contains ones in the first column and a single, normalized dipole template pointing in the CMB dipole direction in the second column.

We can also test the fixed-direction hypothesis with the Bayesian forward-modeling approach.
In the ABC scheme, each mock differs only by the free parameter $\dipamp$ and the shot noise realization.
The inference outputs a posterior distribution over the dipole amplitude constrained to point towards the CMB dipole.

\subsection{Validation of measurement approaches}
\label{sec:validation}

We validate our two approaches by generating fake quasar density maps and injecting a known kinematic dipole.
Besides the input data, the procedure and hyperparameters are identical to those used for the real quasar maps.

\begin{figure}
    \centering
    \includegraphics[width=\linewidth]{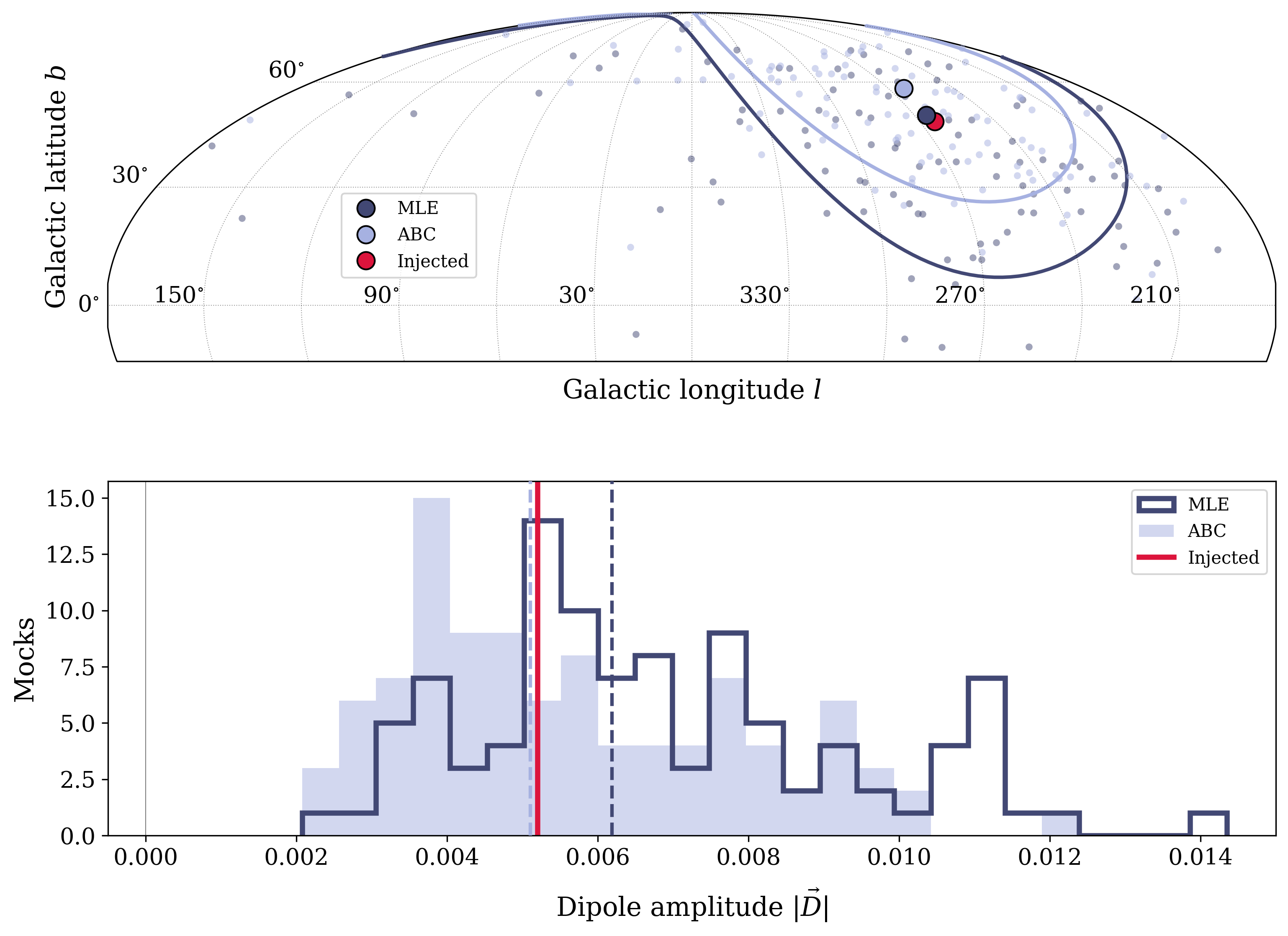}
    \caption{Validation of the dipole measurement methods using 100 fake \quaia $\g$20.0-like quasar density maps. MLE results are shown in dark grey, while ABC results are shown in lighter blue. The injected dipole is shown in red. \textit{Top:} Recovered directions compared to the injected. The larger circles mark the Fisher means, and the contours enclose 68\% of the recovered directions, as circles of fixed angular radius about each Fisher mean. The large scatter in direction results from the different shot noise realizations. \textit{Bottom:} Recovered amplitudes compared to the injected. The dashed lines indicate the median of each method. Note the MLE's small positive bias in $\dipamp$.}
    \label{fig:mock_validation}
\end{figure}

As an example, we consider fake \quaia $\g20.0$-like quasar maps (same mean density, so same noise level) for which the null hypothesis is true: The dipole points in the same direction as the CMB dipole with the expected amplitude of 0.0052 from the Ellis-Baldwin formula (Eq. \ref{eq:ellisbaldwin}).
We measure the dipole in 100 fake maps (i.e different shot noise realizations) using both methods.
The recovered amplitudes and directions are shown in Figure \ref{fig:mock_validation}.
The median recovered dipole amplitudes are consistent with the injected value within the standard deviation:
MLE returns $\dipamp=0.0062\pm 0.0025$, and ABC returns $\dipamp=0.0051\pm 0.0022$.
Notably, the model is linear in the dipole components but not the amplitude, which is a sum of squares.
This introduces a small but expected positive systematic bias in the dipole amplitudes inferred from the linear fit.
Since the MLE is invariant under reparametrization, if the dipole direction is free, the amplitude bias persists regardless of parametrization; it is not a feature of the Cartesian choice \citep{casella_statistical_2002}.
In a set of MLE dipole measurements in $10^4$ fake maps, the average recovered amplitude is 28\% larger than the input.
The bias decreases in the \catwise sample, for which the Gaussian noise approximation is more accurate due to the larger number of sources, to 5\% in $10^4$ fake maps.

For the directions, we compute the Fisher mean of each distribution on the sphere \citep{fisher_dispersion_1953}, which is $(l,b)=(265.1^\circ, 49.9^\circ)$ for MLE and $(l,b)=(262.8^\circ, 58.1^\circ)$ for ABC, $1.8^\circ$ and $9.9^\circ$ from the input direction, respectively.
There is significant scatter in the recovered directions for both methods, mainly due to the shot noise contribution to the dipole in each sample, which pushes the total dipole away from the injected (kinematic) dipole in a random direction on the sky.
Motivated by the S21 result that the dipole is over twice the expected amplitude and $\sim$$\,28^\circ$ from the expected direction, we count the number of realizations with similar measured dipoles to get a sense of the uncertainty spread.
To give a sense of the probability of a seemingly anomalous dipole in data with only a kinetic dipole, we find that with MLE (ABC), 14\% (1\%) of mocks have a dipole amplitude over twice that of the injected amplitude, and 64\% (47\%) of mocks have a dipole over $28^\circ$ from the injected direction.
We note that even in these ``ideal'' quasar samples---isotropic with a dipolar modulation---the shot noise is sufficient to produce a dipole amplitude over twice the CMB expectation at $1.1\sigma$ ($2.3\sigma$) significance.
These values are only meant to give a rough idea of the noise in the samples.
In the following sections we measure the dipole in the real data sets and compute its significance.

\section{Results}
\label{sec:results}
\begin{figure}
    \centering
    \includegraphics[width=\linewidth]{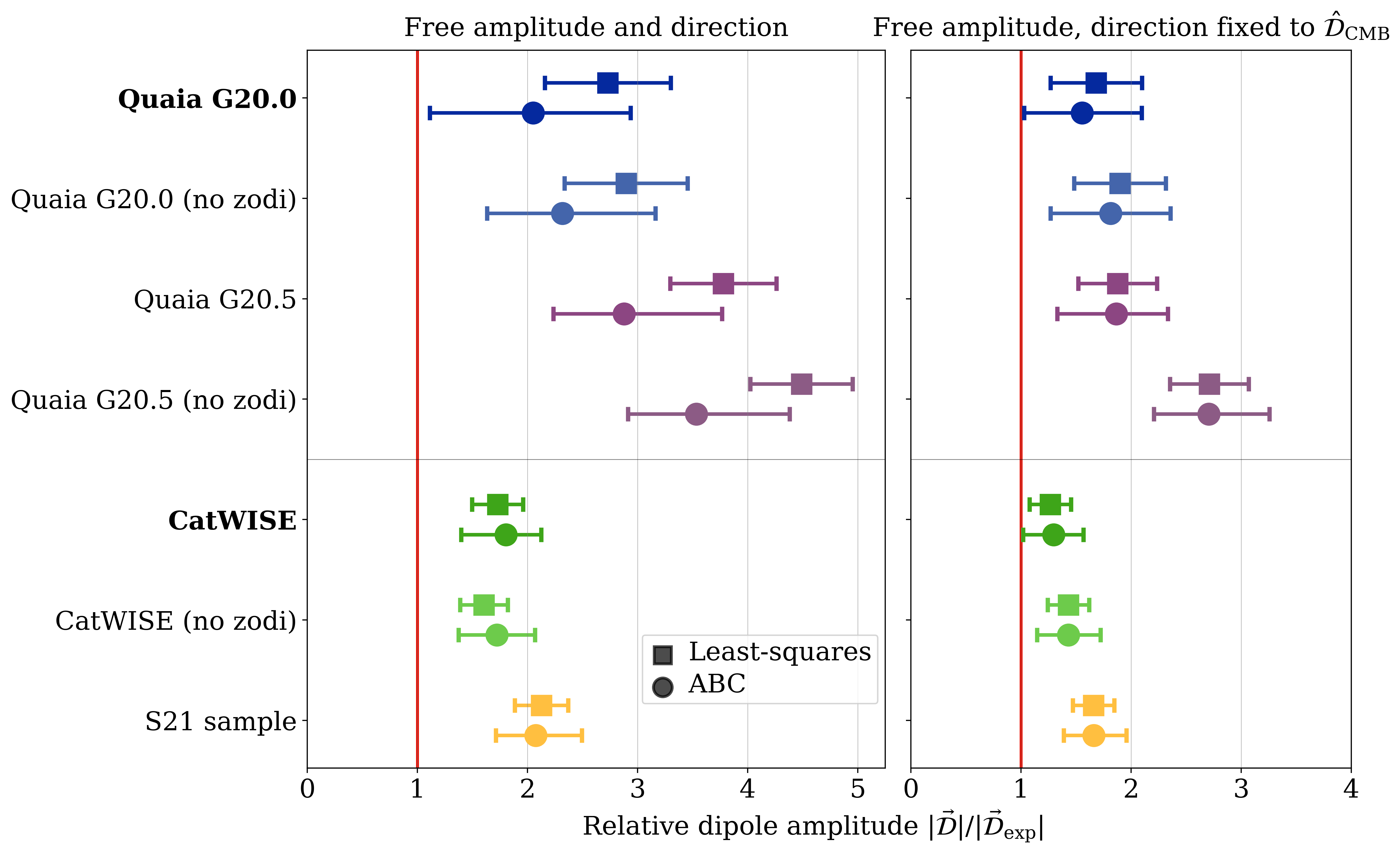}
    \caption{Summary of the dipole amplitude results for each sample, shown relative to the expected amplitudes. The fiducial samples are labeled in bold face. Amplitudes measured using the MLE approach (Section \ref{sec:MLE_method}) are marked with squares, while the amplitudes measured via the Bayesian approach (Section \ref{sec:BFM_method}) are marked with circles. The error bars indicate the $1\sigma$ uncertainty region for the MLE approach and the $16$--$84\%$ credible interval for the Bayesian case. \textit{Left:} The dipole amplitudes measured under the hypothesis that $\dipvec$ has free amplitude and direction. \textit{Right:} The dipole amplitudes measured under the hypothesis that fixes $\hat{\mathcal D}$ to $\hat{\mathcal D}_\mathrm{exp}$.}
    \label{fig:results_summary}
\end{figure}

We measure the dipole in seven total quasar samples (four \quaia and three \catwise) using each approach (likelihood maximization and Bayesian forward-modeling) under each hypothesis (free-direction and fixed-direction).
Figure~\ref{fig:results_summary} summarizes the dipole amplitudes and uncertainties inferred under each hypothesis with each measurement approach.
Overall, the \quaia samples yield amplitudes around $1.6$--$4.5\times$ the expected value.
The measured amplitudes in the \catwise samples are relatively smaller at around $1.3$--$2.1\times$ the expectation.
For all samples, the inferred dipole amplitude decreases when its direction is fixed, as anticipated.

\subsection{Free-direction hypothesis}
\label{sec:free-dir_results}

\begin{figure}
    \centering
    \includegraphics[width=\linewidth]{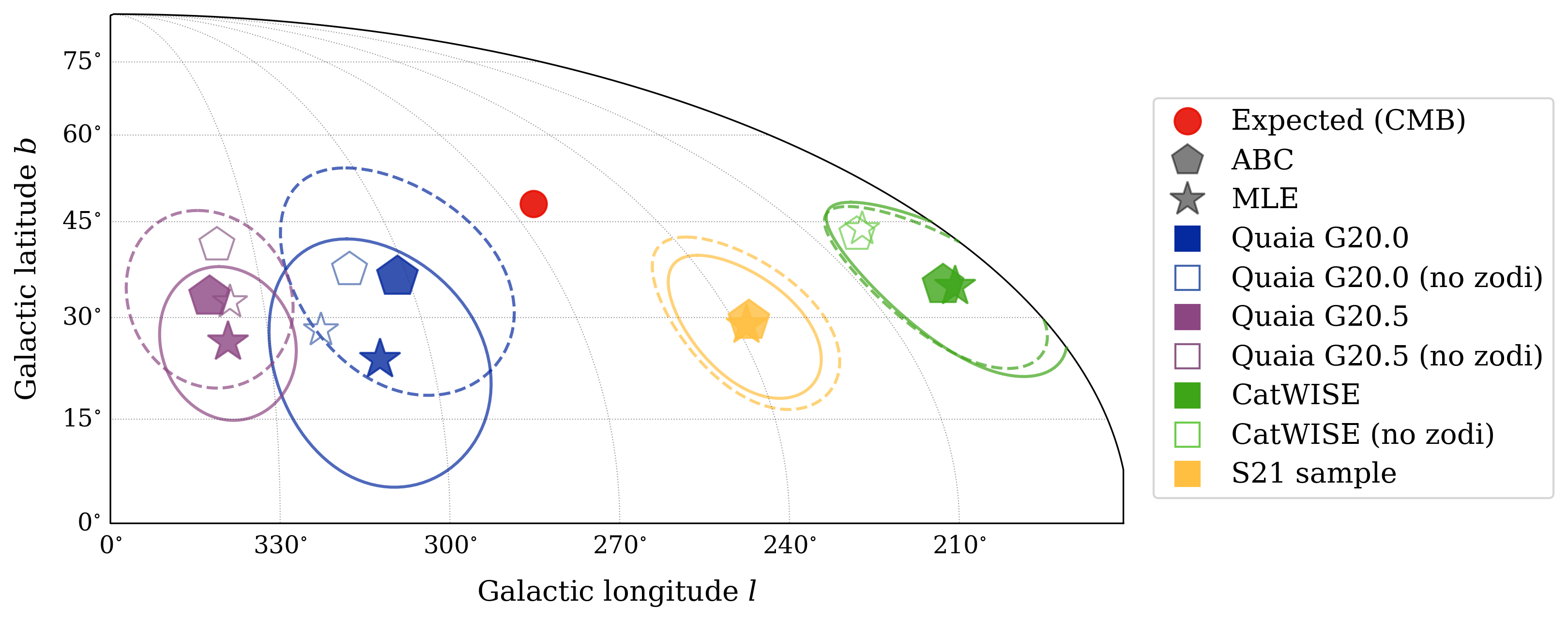}
    \caption{Dipole directions measured in each sample. The stars indicate the results from MLE, while the pentagons mark the directions inferred using the Bayesian approach (ABC). The red dot indicates the expected dipole direction, the kinematic dipole measured from the CMB. The uncertainty on each direction, shown for selected samples, is drawn as a circle (solid for MLE, dashed for ABC) of angular radius $r_{68}$, the $68\%$ uncertainty region defined in Section~\ref{sec:MLE_method}, centered on the best-fit direction.}
    \label{fig:dipole_dirs}
\end{figure}

We measure the dipole in \quaia and \catwise under the hypothesis that the quasar dipole has arbitrary amplitude and direction.
Figure~\ref{fig:dipole_dirs} shows the recovered dipole directions compared to the expectation, using both methods.

Table \ref{tab:MLE_results} reports the dipoles measured in \quaia and \catwise by maximizing the likelihood via a linear least-squares fit as described in Section~\ref{sec:MLE_method}.
For \quaia $\g20.0$, when the healpixels are weighted by the completeness as estimated by the selection function, the measured dipole is $2.7\pm 0.6$ times the expected amplitude of 0.0053 at $3.0\sigma$ significance and $43.4^\circ$ from the CMB dipole direction.
The measured dipole amplitudes are higher in the other \quaia samples, roughly $2.9$--$4.5$ times the expectation.
For \catwise, using S21's construction, the measured dipole is $\dipamp=0.0153$ towards $(l,b)=(238^\circ,29^\circ)$, consistent with the S21 result.
Using the generated \catwise selection function, the measured dipole is $1.7\pm 0.2$ times the expected amplitude of 0.0072 at $3.1\sigma$ confidence, towards $(l,b)=(191^\circ,35^\circ)$, $54^\circ$ from the CMB dipole direction.
The large discrepancy in direction could suggest unmitigated systematics---an underdense or overdense region of the sky---and is inconsistent with the claim that the measured LSS dipole direction matches the expectation from the CMB.

The measured dipole amplitudes are higher than expected in all of the quasar samples.
The \catwise samples yield the smallest ratios between the measured and expected dipole amplitudes.
The dipoles measured in the \quaia samples point $\sim\,$$30^\circ$--$60^\circ$ from the expected direction and are clustered together on the sky, signaling potential shared systematics either in their selection functions or the raw quasar counts.
However, the amplitudes vary widely from 2.7 to 4.5 times the expected value.
When zodiacal light is excluded from the selection function templates, the \quaia amplitudes increase by $5.5\%$ and $18.5\%$ for $\g20.0$ and $\g20.5$, while \catwise's amplitude lowers slightly ($6.5\%$).

\begin{deluxetable*}{lccccc}
\renewcommand{\arraystretch}{1.2}
\tabletypesize{\small}
\tablecaption{Dipole results for the \quaia and \catwise catalogs obtained by maximizing the likelihood (Section~\ref{sec:MLE_method}). The fiducial samples are bold-faced. The second column specifies the measured dipole amplitude $\dipamp$, while the third column gives the ratio of $\dipamp$ to the expected amplitude $\dipamp_\mathrm{exp}$. The fourth column gives the significance of the measured excess over the expected amplitude, $Z = (\dipamp/\dipamp_\mathrm{exp} - 1)/\sigma$, the fifth gives the measured dipole direction in galactic coordinates $(l, b)$, and the final column gives the angular distance from the CMB dipole, $\Delta\theta_\mathrm{CMB}$. The reported uncertainties are $1\sigma$.\label{tab:MLE_results}}
\tablehead{
\multicolumn{1}{l}{Sample} & \colhead{Measured $\dipamp$} & \colhead{$\dipamp/\dipamp_\mathrm{exp}$} & \colhead{$Z\ (\sigma)$} & \colhead{Measured $(l,b)$} & \colhead{$\Delta\theta_\mathrm{CMB}$}
}
\startdata
\textbf{\quaia} $\bm{\g20.0}$ & $\bm{0.0145\pm 0.0030}$ & $\bm{2.73\pm 0.57}$ & \textbf{3.0} & $\bm{(309.7^\circ, 23.7^\circ)}$ & $\bm{43.38^\circ}$ \\
\quaia $\g20.0$ (no zodi) & $0.0153\pm 0.0030$ & $2.90\pm 0.56$ & 3.4 & $(319.8^\circ, 28.1^\circ)$ & $46.98^\circ$ \\
\quaia $\g20.5$ & $0.0178\pm 0.0023$ & $3.78\pm 0.48$ & 5.8 & $(337.8^\circ, 26.3^\circ)$ & $60.20^\circ$ \\
\quaia $\g20.5$ (no zodi) & $0.0211\pm 0.0022$ & $4.49\pm 0.47$ & 7.5 & $(336.5^\circ, 32.4^\circ)$ & $55.40^\circ$ \\
\hline
\textbf{\catwise} & $\bm{0.0124\pm 0.0017}$ & $\bm{1.73\pm 0.23}$ & \textbf{3.1} & $\bm{(191.4^\circ, 34.7^\circ)}$ & $\bm{53.97^\circ}$ \\
\catwise (no zodi) & $0.0116\pm 0.0016$ & $1.61\pm 0.22$ & 2.8 & $(197.2^\circ, 43.8^\circ)$ & $45.19^\circ$ \\
S21 sample & $0.0153\pm 0.0017$ & $2.13\pm 0.24$ & 4.7 & $(238.0^\circ, 28.8^\circ)$ & $27.75^\circ$ \\
\enddata
\end{deluxetable*}

Table \ref{tab:BFM_results} reports the dipoles measured in \quaia and \catwise using the Bayesian forward-modeling approach described in Section~\ref{sec:BFM_method}.
See Appendix~\ref{appendix:posteriors} for the full posterior distributions for each sample.
The recovered dipole amplitudes range from $1.7$--$3.5$ times the expected value at $1.2$--$3.4\sigma$.
The corresponding MLE amplitudes are larger for all \quaia samples by around 30\%, as seen in Figure~\ref{fig:results_summary}, which roughly equals the positive bias present in the recovered amplitudes of the \quaia $\g20.0$ validation mocks (Section~\ref{sec:validation}).
The directions are broadly consistent with the corresponding MLE results, though differences are somewhat larger for the \quaia samples than the \catwise samples, as expected given \quaia's smaller number of sources.

The ABC uncertainties in amplitude are larger than the corresponding MLE uncertainties by a factor of $\sim\,$$1.5$.
One might worry that these inflated uncertainties arise from information loss; since the ABC procedure compresses the data to a coarser resolution, it uses less information than the MLE, which operates on the full-resolution map.
However, the downgrade to $\nside=2$ should lose only a few percent of the information about the dipole signal (Appendix~\ref{appendix:nside_dg}), so the resolution difference cannot fully explain the discrepancy.
More relevantly, the ABC accepts mocks within some tolerance $\epsilon$ which decreases with each successive generation and asymptotes to a finite value if no mock can exactly reproduce the data.
Thus unlike the MLE covariance, which is independent of the data values, the ABC posterior width responds to structure in the data that the model does not include, and so may reflect model misspecification (i.e., if the residuals do not simply resemble Poisson noise); we return to this point in Section~\ref{sec:discussion}.

\begin{deluxetable*}{lccccc}
\renewcommand{\arraystretch}{1.3}
\tabletypesize{\small}
\tablecaption{Dipole results for the \quaia and \catwise samples obtained using the forward-modeling approach (ABC) under the free-direction hypothesis (Section~\ref{sec:BFM_method}). The fiducial samples are bold-faced. The values shown are the medians of each posterior along with the $16$--$84\%$ equal-tailed credible region. The second column specifies the measured dipole amplitude $\dipamp$, while the third column gives the ratio of $\dipamp$ to the expected amplitude $\dipamp_\mathrm{exp}$ (Eq.~\ref{eq:ellisbaldwin}). The fourth column gives the significance of the measured amplitude excess, $Z = (\dipamp/\dipamp_\mathrm{exp} - 1)/\sigma$, where $\sigma$ is the weighted standard deviation of the posterior samples. The fifth column gives the measured dipole direction in galactic coordinates $(l, b)$, and the final column gives the angular distance from the CMB dipole, $\Delta\theta_\mathrm{CMB}$. The reported uncertainties are $1\sigma$.\label{tab:BFM_results}}
\tablehead{
\multicolumn{1}{l}{Sample} & \colhead{Measured $\dipamp$} & \colhead{$\dipamp/\dipamp_\mathrm{exp}$} & \colhead{$Z\ (\sigma)$} & \colhead{Measured $(l,b)$} & \colhead{$\Delta\theta_\mathrm{CMB}$}
}
\startdata
\textbf{\quaia} $\bm{\g20.0}$ & $\bm{0.0109^{+0.0047}_{-0.0049}}$ & $\bm{2.05^{+0.88}_{-0.92}}$ & \textbf{1.2} & $\bm{(302.0^\circ, 36.3^\circ)}$ & $\bm{30.13^\circ}$ \\
\quaia $\g20.0$ (no zodi) & $0.0123^{+0.0044}_{-0.0036}$ & $2.32^{+0.83}_{-0.68}$ & 1.8 & $(311.3^\circ, 37.4^\circ)$ & $35.74^\circ$ \\
\quaia $\g20.5$ & $0.0134^{+0.0041}_{-0.0029}$ & $2.85^{+0.87}_{-0.61}$ & 2.2 & $(340.4^\circ, 33.2^\circ)$ & $57.45^\circ$ \\
\quaia $\g20.5$ (no zodi) & $0.0166^{+0.0040}_{-0.0029}$ & $3.53^{+0.85}_{-0.61}$ & 3.4 & $(337.5^\circ, 41.3^\circ)$ & $50.75^\circ$ \\
\hline
\textbf{\catwise} & $\bm{0.0130^{+0.0023}_{-0.0029}}$ & $\bm{1.80^{+0.32}_{-0.41}}$ & \textbf{2.2} & $\bm{(193.5^\circ, 35.0^\circ)}$ & $\bm{52.46^\circ}$ \\
\catwise (no zodi) & $0.0124^{+0.0025}_{-0.0025}$ & $1.72^{+0.35}_{-0.34}$ & 2.1 & $(199.7^\circ, 43.0^\circ)$ & $43.99^\circ$ \\
S21 sample & $0.0149^{+0.0030}_{-0.0026}$ & $2.08^{+0.42}_{-0.36}$ & 2.8 & $(237.0^\circ, 29.5^\circ)$ & $27.77^\circ$ \\
\enddata
\end{deluxetable*}

\subsection{Fixed-direction hypothesis}
\label{sec:fixed-dir_results}

\begin{figure}
    \centering
    \includegraphics[width=\linewidth, trim=2cm 1cm 2cm 1cm, clip]{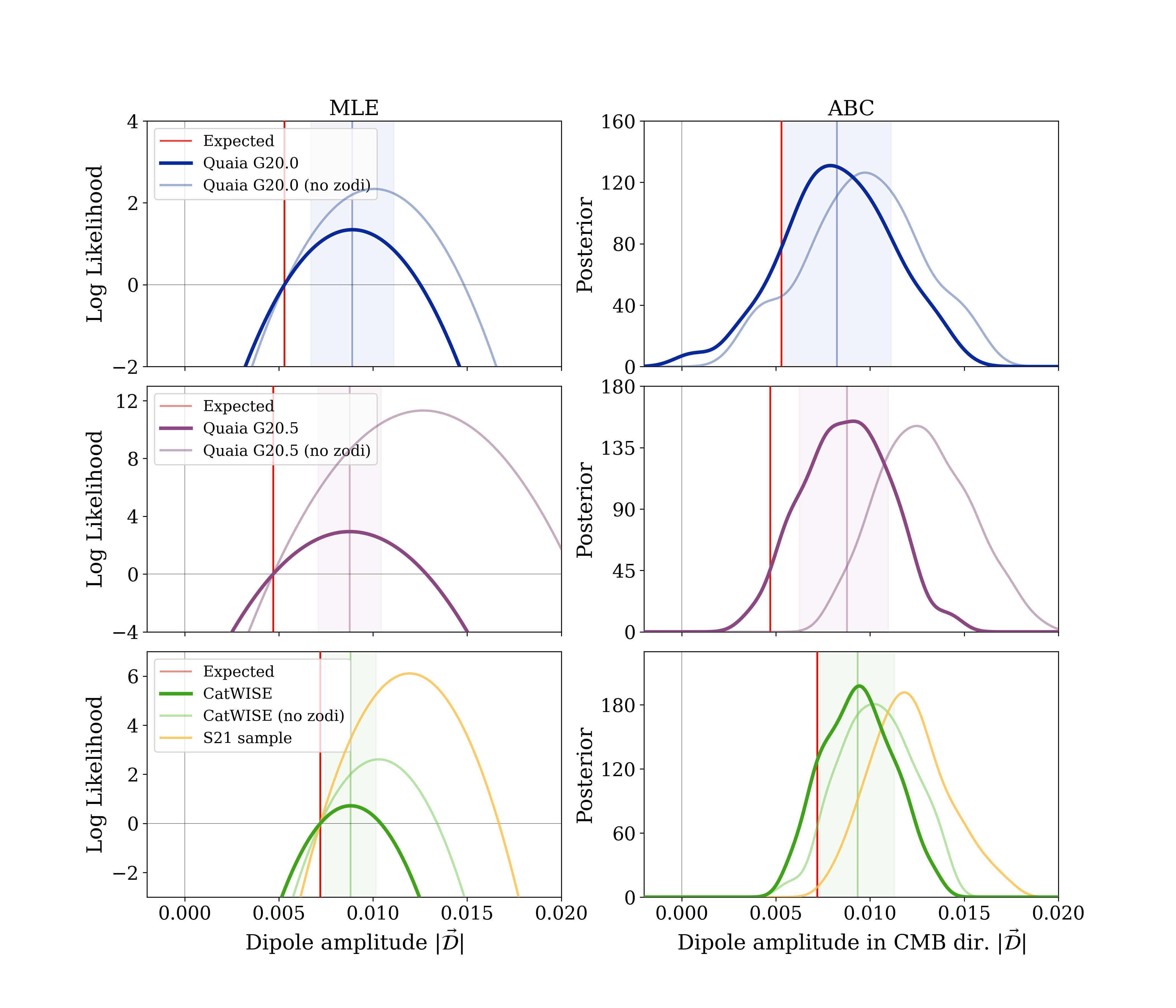}
    \caption{Results for all samples under the hypothesis that the quasar dipole points in the CMB dipole direction with arbitrary amplitude. The top, middle, and bottom panels show the \quaia $\g20.0$, \quaia $\g20.5$, and \catwise samples, respectively. The red vertical lines indicate the expected amplitude (Eq. \ref{eq:ellisbaldwin}). \textit{Left:} Log likelihoods as a function of dipole amplitude, relative to the null (the $Q$ value from Eq.~\ref{eq:Q}). The vertical colored lines indicate the maximum likelihood amplitude for the main sample in each panel. \textit{Right:} Posterior distributions for all samples from ABC inference with the dipole amplitude as the only free parameter. The vertical colored lines indicate the median of the posterior, and the shaded vertical areas indicate the $16$--$84\%$ region of the main sample posterior in each panel.}
    \label{fig:results_H2}
\end{figure}

We measure the dipole in \quaia and \catwise under the hypothesis that the quasar dipole points in the CMB dipole direction with arbitrary amplitude.
The results for all samples are shown in Figure~\ref{fig:results_H2}.

Table~\ref{tab:MLE_results_H2} reports the amplitudes of the dipoles fixed to the CMB dipole direction using the maximum-likelihood approach described in Section~\ref{sec:MLE_method}.
We compute the likelihood given the hypothesis that the dipole points in the CMB dipole direction with an amplitude which is a factor of $q$ larger than the expected value (H1).
The relative amplitudes (the $q$ factors) are $1.7\pm0.4$ at $1.6\sigma$ for the fiducial \quaia $\g20.0$ and $1.3\pm0.2$ at $1.4\sigma$ for the fiducial \catwise sample.
All amplitudes decrease when the dipole is constrained to point in the CMB dipole direction, as expected.
The inferred amplitudes decrease by around $10\%$ in both catalogs when the selection function includes zodiacal light, reducing the tension with the expected value from $2.1\sigma$ to $1.6\sigma$ for \quaia $\g20.0$, and from $2.3\sigma$ to $1.4\sigma$ for \catwise.

Table~\ref{tab:ABC_results_H2} reports the amplitudes of the dipoles under the fixed-direction hypothesis measured using the Bayesian forward-modeling approach described in Section~\ref{sec:BFM_method}.
For \quaia $\g20.0$, the inferred dipole amplitude along the CMB dipole direction is $0.0082^{+0.0029}_{-0.0028}$, roughly 1.6 times the expected value of 0.0053 at $1.0\sigma$ confidence.
For \catwise, the inferred dipole amplitude along the CMB dipole direction is $0.0093^{+0.0020}_{-0.0020}$, roughly 1.3 times the expected value of 0.0072 at $1.2\sigma$ confidence.
Compared to the free-direction hypothesis, 
all amplitude tensions decrease or stay the same under the fixed-direction hypothesis.
With both fiducial samples consistent with the expected dipole at around $1\sigma$, we find no significant dipole tension under this hypothesis.

\begin{deluxetable}{lccc}
\renewcommand{\arraystretch}{1.2}
\tablecaption{Dipole results for the \quaia and \catwise samples from the likelihood ratio test described in Section~\ref{sec:fixed-dir}. The fiducial samples are in bold face. The first column specifies the measured dipole amplitude $\dipamp$, while the second column gives the ratio of $\dipamp$ to the expected amplitude $\dipamp_\mathrm{exp}$ (Eq.~\ref{eq:ellisbaldwin}). The reported uncertainties are $1\sigma$. The last column gives the $Z$-score, the number of standard deviations between the excess and the expectation.\label{tab:MLE_results_H2}}
\tablehead{
\multicolumn{1}{l}{Sample} & \colhead{Measured $\dipamp$} & \colhead{$\dipamp/\dipamp_\mathrm{exp}$} & \colhead{$Z\ (\sigma)$}
}
\startdata
\textbf{\quaia} $\bm{\g20.0}$ & $\bm{0.0089\pm 0.0022}$ & $\bm{1.68\pm 0.42}$ & \textbf{1.6} \\
\quaia $\g20.0$ (no zodi) & $0.0101\pm 0.0022$ & $1.90\pm 0.42$ & 2.1 \\
\quaia $\g20.5$ & $0.0088\pm 0.0017$ & $1.88\pm 0.36$ & 2.4 \\
\quaia $\g20.5$ (no zodi) & $0.0127\pm 0.0017$ & $2.71\pm 0.36$ & 4.8 \\
\hline
\textbf{\catwise} & $\bm{0.0091\pm 0.0014}$ & $\bm{1.27\pm 0.19}$ & \textbf{1.4} \\
\catwise (no zodi) & $0.0103\pm 0.0014$ & $1.43\pm 0.19$ & 2.3 \\
S21 sample & $0.0119\pm 0.0014$ & $1.66\pm 0.19$ & 3.5 \\
\enddata
\end{deluxetable}

\begin{deluxetable}{lccc}
\renewcommand{\arraystretch}{1.3}
\tablecaption{Dipole amplitudes in the \quaia and \catwise samples under the second hypothesis, where the number-count dipole direction is fixed to the CMB dipole direction, measured using the forward-modeling approach described in Section~\ref{sec:fixed-dir}. The fiducial samples are bold-faced. The values shown are the medians of each posterior along with the $16$--$84\%$ credible region. The last column gives the $Z$-score.\label{tab:ABC_results_H2}}
\tablehead{
\multicolumn{1}{l}{Sample} & \colhead{Measured $\dipamp$} & \colhead{$\dipamp/\dipamp_\mathrm{exp}$} & \colhead{$Z\ (\sigma)$}
}
\startdata
\textbf{\quaia} $\bm{\g20.0}$ & $\bm{0.0082^{+0.0029}_{-0.0028}}$ & $\bm{1.56^{+0.54}_{-0.53}}$ & \textbf{1.0} \\
\quaia $\g20.0$ (no zodi) & $0.0096^{+0.0029}_{-0.0029}$ & $1.81^{+0.54}_{-0.55}$ & 1.4 \\
\quaia $\g20.5$ & $0.0088^{+0.0022}_{-0.0025}$ & $1.87^{+0.47}_{-0.54}$ & 1.8 \\
\quaia $\g20.5$ (no zodi) & $0.0127^{+0.0026}_{-0.0024}$ & $2.71^{+0.55}_{-0.50}$ & 3.3 \\
\hline
\textbf{\catwise} & $\bm{0.0093^{+0.0020}_{-0.0020}}$ & $\bm{1.30^{+0.27}_{-0.28}}$ & \textbf{1.2} \\
\catwise (no zodi) & $0.0103^{+0.0021}_{-0.0020}$ & $1.43^{+0.29}_{-0.28}$ & 1.6 \\
S21 sample & $0.0120^{+0.0021}_{-0.0020}$ & $1.66^{+0.30}_{-0.27}$ & 2.3 \\
\enddata
\end{deluxetable}

\section{Discussion and Conclusions}
\label{sec:discussion}

In this work, we measured the number-count dipole in the distribution of quasars and found mild-to-moderate tensions between the measured dipoles and the kinematic expectation from our peculiar motion through the Universe.
In all samples, under both hypotheses and both methods, the measured dipole amplitude exceeds the expected amplitude.
However, the significance of the excess in our fiducial samples is fairly modest, remaining $\le 3.1\sigma$ under the free-direction hypothesis and $\le 1.6\sigma$ under the fixed-direction hypothesis.
The tension is larger in some of the other samples, reaching $7.5\sigma$ for \quaia $\g20.5$ using a selection function modeled without zodiacal light using the MLE, but since this catalog is less pure and the number-count dipole is especially sensitive to spurious sources (Section~\ref{sec:quaia}), we do not take it as our most reliable measurement.
\citet{mittal_cosmic_2024} also found evidence that the \quaia $\g20.5$ sample contained spurious sources near the galactic center and could not be fit well by a single dipole.
For all samples tested, the recovered dipole directions point $\sim$$\,30$--$60^\circ$ from the CMB dipole and are inconsistent with the CMB dipole direction within uncertainties.

The largest tension in the fiducial samples is $3.1\sigma$ for \catwise, closely followed by $3.0\sigma$ for \quaia $\g20.0$, both under the free-direction hypothesis with MLE.
Using the ABC approach, the tensions drop to $2.2\sigma$ and $1.2\sigma$ respectively.
The MLE approach under the free dipole direction has a known positive bias in recovered amplitude.
This bias is small for \catwise but larger for \quaia $\g20.0$, which has fewer sources and thus is noisier.
The observed MLE/ABC amplitude ratio of $\sim$$\,1.3$ for the \quaia samples roughly matches the $28\%$ bias seen in the \quaia $\g20.0$ mock maps (Section~\ref{sec:validation}).
Additionally, the computed MLE errors are lower limits on the true error, and we expect the ABC error estimates to be higher for a few reasons.
ABC samples the posterior of mocks whose distance to the data falls within some threshold $\epsilon$.
The posterior is only exact in the limit $\epsilon\rightarrow 0$; a finite tolerance smears it.
Importantly, with ABC's adaptive acceptance threshold, if the data contain structure that no mock can reproduce, this threshold stalls at a higher floor and the posterior stays wider.

These tensions could reflect either a physical anomaly or unmodeled systematics, such as model misspecification or residual selection effects.
The selection functions are empirical fits to a set of systematics templates, so any large-scale systematic not captured by those templates may remain in the maps as a spurious density gradient.
The dipole amplitude is a sub-percent signal in the number counts, and any density trend of comparable amplitude will contribute to the total dipole, the quantity measured using these approaches.
For example, even after the selection function correction, the residual trend in the \catwise source density with ecliptic latitude is $\sim$$\,0.8\%$, comparable to the expected kinematic amplitude of $\sim$$\,0.7\%$.
Both the MLE and ABC methods produce estimates of the dipole assuming that the model correctly describes the data.
However, in the MLE case, the uncertainties do not reflect any model misspecification and thus may be underestimates of the true error.
In the ABC case, the posterior width does depend on how well the data are fit by the model, given the adaptive acceptance threshold.
We see larger estimated amplitude uncertainties with ABC than MLE, which could reflect model misspecification such as from the presence of residual systematics.
Another potential concern, raised by e.g., \citet{singal_cosmic_2024}, is whether the selection function fit might wash out the dipole signal, since it assumes an isotropic underlying source distribution.
A more rigorous approach would simultaneously fit the dipole along with the systematics templates; we leave this to future studies.

Several of our results suggest that the dipole measurements  are sensitive to the selection function model at a level comparable to the statistical uncertainty.
For the \catwise catalog, replacing the S21 ecliptic-latitude correction with our template-based selection function lowers the amplitude and significance across both methods.
In the MLE case, switching only the selection function reduces the tension from $4.7\sigma$ to $3.1\sigma$.
The relative dipole amplitude decreases from $2.1$ to $1.7$, while the best-fit direction shifts by $\sim$$\,40^\circ$.
Such a large shift from a change in reasonable assumptions about selection effects further suggests underestimated uncertainties and that the selection functions remain incomplete.
The inclusion of an additional physically motivated systematics template---zodiacal light---in the selection function lowers the \quaia dipole amplitude, though in \catwise under the free-direction hypothesis it slightly increases.
Moreover, the measured dipole directions cluster on the sky, with the \quaia dipoles grouped at higher galactic longitudes and the \catwise samples grouped at lower longitudes.
This grouping is expected if a systematic common to each catalog contaminates the kinematic dipole.
The samples constructed from the same catalogs share sources, and therefore shot noise, so similar directions would also arise from the shot noise contribution to the dipole.
Whether due to systematics or shot noise, the grouped dipole directions on the sky suggest the presence of a significant non-kinematic contribution to the total dipole measured in each catalog.

Apart from measurement uncertainties, the expected amplitude itself relies on several idealized assumptions.
The Ellis-Baldwin formula (Eq.~\ref{eq:ellisbaldwin}) assumes that individual quasar spectral energy distributions obey power laws, such that the source population at the flux limit can be characterized by a single effective spectral index $\alpha_\mathrm{eff}$.
Perhaps most importantly, the Ellis-Baldwin formula assumes a purely flux-limited sample, i.e., that the sources are selected via a single cut in apparent magnitude.
However, both quasar catalogs involve more complicated selection, with \quaia in particular based on color cuts in both \gaia and \wise photometry.
These additional cuts introduce correction terms to the expected dipole, which we do not include here.
The uncertainties reported in this work ignore uncertainties in the expected dipole calculation, and proper inclusion of theoretical error could further reduce the tension.

There is also a post hoc selection of hypotheses that bears on how these sigma values should be interpreted, in particular for the dominant claim in the literature (Section~\ref{sec:fixed-dir}).
The dipole measurements are performed on data that are non-trivially correlated with the data in which the hypothesis itself was developed.
That is, the data are used twice, in some sense---once to make the hypothesis and once to test it.
In such situations, the computed $p$-values are always too small and sigma-levels are always too high; they deliver too much apparent significance.
There ought to be a discount placed on any claim of significance because the hypothesis was tailored to effects already seen in the data.
The statistics literature discusses this and related problems under different names, including ``garden of forking paths,'' ``double dipping,'' ``HARKing,'' and ``testing hypotheses suggested by the data'' \citep{double, hark}.
Much astrophysics discovery work falls into this category; it is why many seemingly significant discoveries and anomalies go away or are reduced in importance over time.
The fixed-direction dipole hypothesis was motivated by the same \catwise and \nvss data, so its significance also carries this discount.

Upcoming data sets will substantially sharpen this test.
\gaia DR4, released in December 2026 and based on 66 months of observations (compared to 34 for DR3), provides five million quasar candidates along with epoch BP/RP spectra \citep{gaia_2016, brown_gaia_2026}.
\spherex, now completing its all-sky survey in 102 spectral channels from $0.75$--$5.0\,\mu\mathrm{m}$, offers an independent infrared selection of quasars with survey systematics distinct from \wise \citep{bock_spherex_2026}.
In the radio, the Square Kilometre Array (SKA), a next-generation telescope currently under construction, will for the first time probe the cosmic dipole at superhorizon scales \citep{bertacca_cosmic_2026, schwarz_testing_2015, dewdney_square_2009}.
The cosmic dipole measurement greatly improves as sample size increases, and multiple catalogs will permit cross-correlated tests in which the true kinematic dipole should appear consistently across tracers with different selection functions.

Overall, we do find a dipole in the distribution of quasars with high amplitude compared to the CMB expectation.
However, the significance of this excess displays a wide range across our samples, analysis methods, and details of the selection function modeling; thus we conclude that the dipole excess as measured in current data sets does not currently pose a challenge to the cosmological model.

\section{Acknowledgements, Data Access, and Software}
The authors would like to thank Arefe Abghari, Michael Blanton, Tzu-Ching Chang, Yun-Ting Cheng, Konstantin Karchev, Adam Lidz, Douglas Scott, and Aditya Vijaykumar for helpful discussions.
They are especially grateful to Nathan Secrest and Sebastian von Hausegger for sharing their code and data products, as well as for many useful comments.
They additionally thank the members of the \quaia group, especially Giulio Fabbian and David Alonso, for valuable feedback throughout the project.
This work greatly benefited from conversations at the Quasar Bazaar Hackweek, hosted at the Institute for Fundamental Physics of the Universe (IFPU) in 2026 February.
A.W. was supported by NSF grant PHY-2513312 and by the Simons Collaboration on Black Holes and Strong Gravity through grant SFI-MPS-BH-00012593-07.
K.S.F. received support from the Kavli Institute for Particle Astrophysics and Cosmology at Stanford and SLAC and from the U.S. Department of Energy under contract number DE-AC02-76SF00515 to SLAC National Accelerator Laboratory.
The Flatiron Institute is a division of the Simons Foundation.

\textit{Data access:} The \quaia catalogs and their selection functions (excluding zodi) can be accessed at \url{https://zenodo.org/records/8060755} \citep{storey-fisher_quaia_2024}.
The other data products used in our analysis will be made available upon request to the authors, and will be made publicly available soon.

\textit{Software:} \texttt{astropy} \citep{astropy_2022}, \texttt{numpy} \citep{harris2020array}, \texttt{scipy} \citep{2020SciPy-NMeth}, \texttt{healpy} \citep{Zonca2019, 2005ApJ...622..759G}, \texttt{pyABC} \citep{schalte_pyabc_2022}, \texttt{matplotlib} \citep{Hunter:2007}

\bibliographystyle{aasjournalv7}
\bibliography{references,extra_references}

\appendix 
\section{Optimal pixel resolution for ABC}
\label{appendix:nside_dg}
The ABC inference method (Section \ref{sec:BFM_method}) compares each mock to the observed data through a summary statistic and accepts mocks whose distance from the data falls below a tolerance $\epsilon$.
The resulting posterior is a good approximation to the truth in the limit of small $\epsilon$, and the number of simulations needed to reach a given $\epsilon$ grows rapidly with the dimension of the summary statistic: in high dimensions, the distance between any mock and the data becomes dominated by noise accumulated across many components, so the distance becomes a poor discriminator between parameter values \citep{prangle_summary_2018, blum_approximate_2010}.
At full resolution ($\nside=64$), shot noise dominates the distance at scales that contain almost no information about the dipole.
Downgrading the map averages down this small-scale noise while preserving the large-scale dipole signal, but if the resolution is too coarse, the map will lose a meaningful amount of dipole information.
To choose a resolution that balances these effects, we compute the Fisher information loss about the dipole relative to the full-resolution map as a function of pixel resolution.

The probability of observing $n_p$ quasars in pixel $p$ given the expected number $\lambda_p$ follows a Poisson distribution,
\begin{equation}
    P(n_p|\lambda_p) = \frac{\lambda_p^{n_p} e^{-\lambda_p}}{n_p!}
\end{equation}
where $\lambda_p$ is a function of the dipole parameters $\vec\theta$.
Assuming independent pixels, the log likelihood is
\begin{equation}
    \ln\mathcal L(\bm\theta) = \sum_p [n_p\ln\lambda_p(\bm\theta) -\lambda_p(\bm\theta)-\ln n_p!]
\end{equation}
The score is the derivative of the log likelihood,
\begin{align}
    \partial_i\ln\mathcal L(\vec\theta) &= \sum_p (n _p-\lambda_p)\frac{\partial_i\lambda_p}{\lambda_p} \equiv \sum_p (n _p-\lambda_p)\,u_{ip}
\end{align}
with $\partial_i\equiv\partial/\partial\theta_i$, and we define $u_{ip}\equiv\partial_i\lambda_p/\lambda_p$, the fractional sensitivity of the expected quasar count to the change in parameter $\theta_i$.
Following Eq. A.1 of \citet{ly_tutorial_2017}, the Fisher information matrix is the covariance of the score,
\begin{align}
\label{eq:Fish}
    \bm I_{ij} &= \mathrm{Cov}\left(\partial_i\ln\mathcal L,\partial_j\ln\mathcal L\right) \\
    &= E\left[\sum_p(n_p-\lambda_p)u_{ip}\sum_{p'}(n_{p'}-\lambda_{p'})u_{jp'}\right] \\
    &= \sum_{p,p'}u_{ip}u_{jp'}E[(n_p-\lambda_p)(n_{p'}-\lambda_{p'})] \\
    &= \sum_{p,p'}u_{ip}u_{jp'}\mathrm{Cov}(n_p,n_{p'})
\end{align}
Assuming independent pixels, $\mathrm{Cov}(n_p,n_{p'})=0$ for $p\neq p'$, and the variance of a Poisson variable is its mean, so the Fisher matrix for the full-resolution map is
\begin{equation}
    \bm I^{(1)}_{ij} = \sum_p \lambda_p u_{ip}u_{jp}
\end{equation}

We want to determine how the Fisher information depends on the pixel resolution of the number-count map.
When we downgrade the map to a lower resolution, the expectation of superpixel $P$ is $\Lambda_P\equiv\sum_{p\in P}\lambda_p$ and we can define a similar derivative term
\begin{equation}
    U_{iP}\equiv\frac{\partial_i\Lambda_P}{\Lambda_P} = \frac{1}{\Lambda_P}\sum_{p\in P}\partial_i\lambda_p = \frac{1}{\Lambda_P}\sum_{p\in P}\lambda_p u_{ip} =\langle u_i\rangle_P
\end{equation}
with $\langle\cdot\rangle_P$ the $\lambda$-weighted mean over the subpixels in $P$.
The Fisher information at the lower resolution is a sum over all superpixels,
\begin{equation}
    \bm I^{(2)}_{ij} = \sum_P \Lambda_P \langle u_i\rangle_P\langle u_j\rangle_P
\end{equation}
We can regroup the full-resolution matrix by superpixel as
\begin{equation}
    \bm I^{(1)}_{ij} = \sum_P\sum_{p\in P}\lambda_p u_{ip}u_{jp} = \sum_P\Lambda_P\langle u_i u_j\rangle_P
\end{equation}
so the two matrices differ by the product average of $u$.
The information loss is
\begin{align}
    \bm I^{(1)}_{ij} - \bm I^{(2)}_{ij} &= \sum_P\Lambda_P\left[\langle u_i u_j\rangle_P -\langle u_i\rangle_P\langle u_j\rangle_P\right] \\
    &= \sum_P\Lambda_P\,\mathrm{Cov}_P(u_i,u_j)
    \label{eq:loss}
\end{align}
Using the dipole model, the expectation $\lambda_p$ is
\begin{equation}
    \lambda_p = \bar n\,c_p[1+\vec d\cdot\vec D_p]
\end{equation}
with $\vec D_p$ the dipole templates (Eq. \ref{eq:dipole_dot}) and $c_p$ the completeness in pixel $p$.
The sensitivity $u_{ip}$ is
\begin{equation}
    u_{ip} = \frac{\partial_i\lambda_p}{\lambda_p} = \frac{D_{ip}}{1+\vec d\cdot\vec D_p}
\end{equation}
and the covariance of superpixel $P$ is
\begin{equation}
    \mathrm{Cov}_P(u_i,u_j) = \sum_{p\in P} w_p u_{ip}u_{jp} -\left(\sum_{p\in P}w_pu_{ip}\right)\left(\sum_{p'\in P}w_{p'}u_{jp'}\right)
\end{equation}
with weights $w_p\equiv\lambda_p/\Lambda_P$.
With expected dipole $d\sim10^{-2}$, we approximate the exact loss by taking $d\rightarrow 0$.
In this limit,
\begin{align}
    u_{ip}&\rightarrow D_{ip}\\
    w_p&\rightarrow \frac{c_p}{C_P} \\
    \Lambda_P&\rightarrow\bar n\,C_P
\end{align}
with $C_P\equiv\sum_{p\in P} c_p$ the sum of the pixel completeness in superpixel $P$.
The covariance becomes
\begin{align}
    \mathrm{Cov}_P(u_i,u_j)&\simeq \frac{1}{C_P}\sum_{p\in P} c_pD_{ip}D_{jp}-\frac{1}{C_P^2}\sum_{p\in P}c_pD_{ip}\sum_{p'\in P}c_{p'}D_{jp'} \\
    &= \frac{1}{C_P}\sum_{p\in P} c_pD_{ip}D_{jp}-\frac{M_{iP}M_{jP}}{C_P^2}
\end{align}
with $M_{iP}\equiv\sum_{p\in P}c_p D_{ip}$ the completeness-weighted total of the $i$th dipole template in superpixel $P$.
Then the Fisher information loss in the downgraded map (following Eq. \ref{eq:loss}) is
\begin{align}
    \bm I^{(1)}_{ij} - \bm I^{(2)}_{ij} &\simeq \bar n\sum_P C_P\left(\frac{1}{C_P}\sum_{p\in P} c_pD_{ip}D_{jp}-\frac{M_{iP}M_{jP}}{C_P^2}\right) \\
    &= \bar n\left(\sum_p c_pD_{ip}D_{jp} -\sum_P\frac{M_{iP}M_{jP}}{C_P}\right)
    \label{eq:final_loss}
\end{align}

The smallest achievable $1\sigma$ error on component $i$ of the dipole saturates the Cramér-Rao bound,
\begin{equation}
    \sigma_i = \sqrt{\bm I_{ii}^{-1}}
\end{equation}
and we define the error inflation as the ratio of the $1\sigma$ error of the downgraded map to that of the full-resolution map.

\begin{deluxetable*}{cccc}
\renewcommand{\arraystretch}{1.2}
\tabletypesize{\small}
\tablecaption{Fisher information loss about the dipole as a function of healpixel resolution of the quasar map relative to the full-resolution $\nside=64$. The second column lists the number of unmasked/total superpixels in the map, relevant for the ABC dimensionality. The third column reports the trace loss, $\mathrm{tr}(\bm I^{(1)}-\bm I^{(2)})\,/\,\mathrm{tr}\,\bm I^{(1)}$, and the fourth column gives the error inflation relative to the full resolution in galactic coordinates.\label{tab:info_loss}}
\tablehead{
\colhead{$\nside$} & \colhead{Unmasked superpixels} & \colhead{Trace loss} & \colhead{Error inflation $(x,y,z)$}
}
\startdata
1 & 12/12 & $14.0\%$ & $(1.204, 1.211, 1.014)$ \\
2 & 36/48 & $4.0\%$ & $(1.046, 1.047, 1.005)$ \\
4 & 122/192 & $1.1\%$ & $(1.012, 1.012, 1.001)$ \\
8 & 428/768 & $0.27\%$ & $(1.003, 1.003, 1.000)$ \\
16 & 1591/3072 & $0.07\%$ & $(1.001, 1.001, 1.000)$ \\
\enddata
\end{deluxetable*}

Table \ref{tab:info_loss} reports the Fisher information loss and error inflation as a function of map resolution, from $\nside=1$--$16$.
ABC requires low dimensionality to be computationally tractable, but we want minimal information loss about the number-count dipole.
With 36 unmasked pixels, $\nside=2$ loses only $4.0\%$ of the full-resolution dipole information but reduces the dimensionality of the summary statistic by close to three orders of magnitude ($25593\rightarrow 36$ pixels), so we choose $\nside=2$ as the downgrade resolution for the ABC summary statistic.

\section{ABC posterior distributions}
\label{appendix:posteriors}

\begin{figure}
    \centering
    \includegraphics[width=\linewidth]{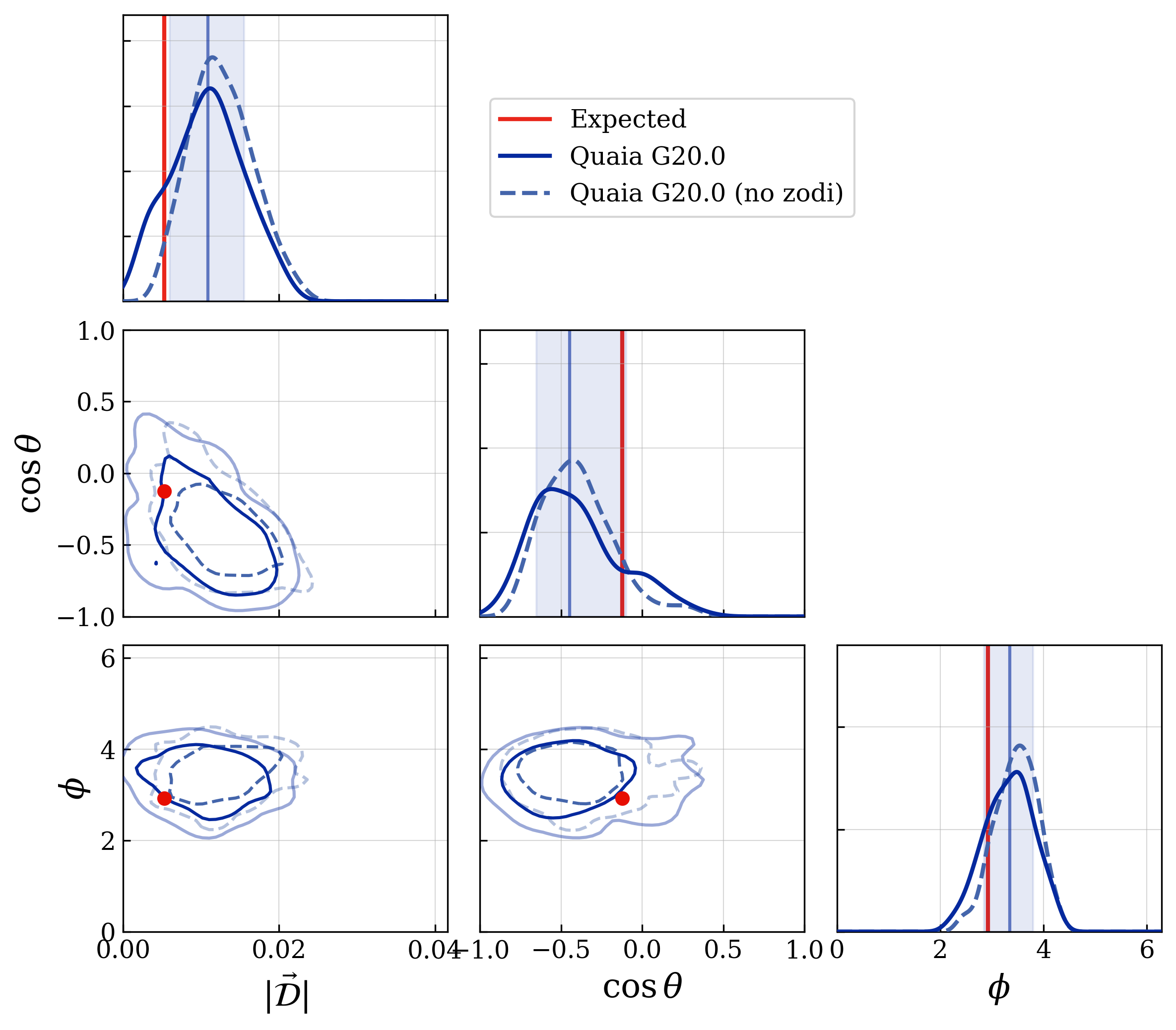}
    \caption{Dipole posteriors for the \quaia $\g20.0$ samples using ABC with a free dipole amplitude and direction. The red dots (vertical lines) in the 2D (1D) posteriors indicate the expected values (Eq.~\ref{eq:ellisbaldwin}). The solid blue curves show the results using the fiducial \quaia $\g20.0$ selection function, while the dashed blue curves correspond to results using the selection function generated without zodiacal light templates. The shaded regions of the 1D posteriors indicate the $1\sigma$ region of the fiducial sample, and the 2D posteriors show the $1\sigma$ and $2\sigma$ regions. The axis limits match the prior range.}
    \label{fig:ABC_quaia_G20.0_free_results}
\end{figure}

\begin{figure}
    \centering
    \includegraphics[width=\linewidth]{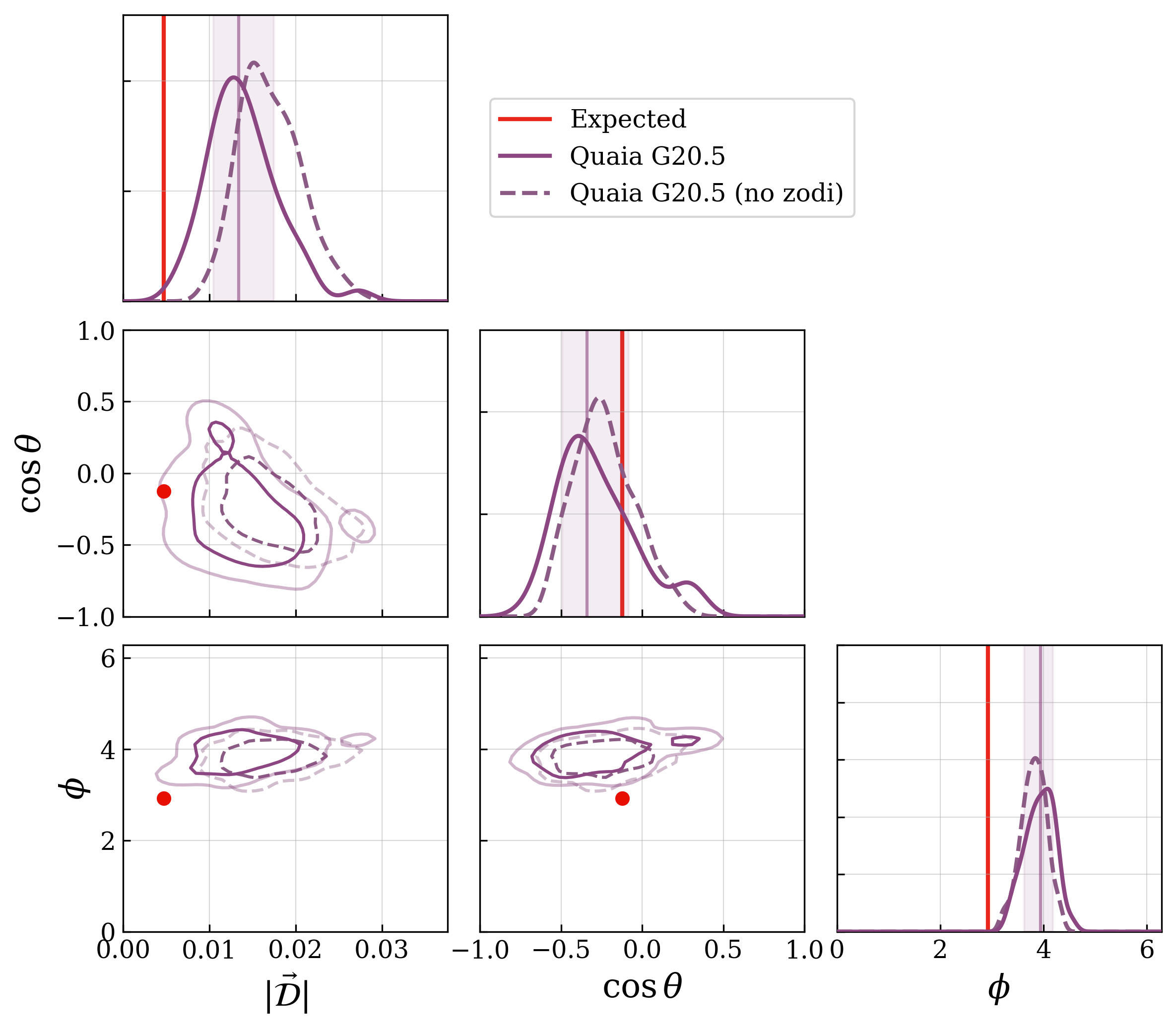}
    \caption{Dipole posteriors for the \quaia $\g20.5$ samples as in Figure \ref{fig:ABC_quaia_G20.0_free_results}.}
    \label{fig:ABC_quaia_G20.5_free_results}
\end{figure}

\begin{figure}
    \centering
    \includegraphics[width=\linewidth]{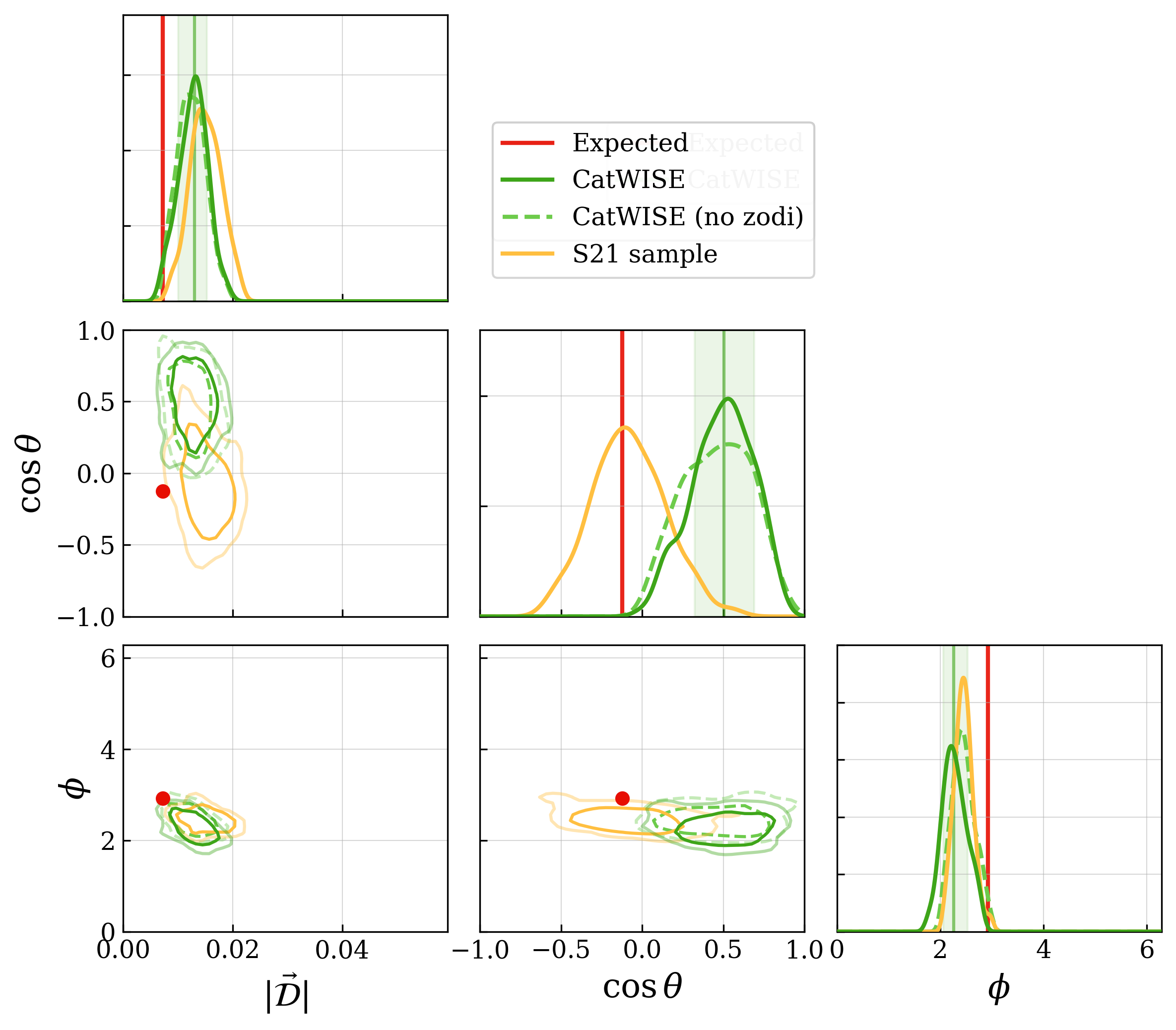}
    \caption{Dipole posteriors for the \catwise samples as in Figure \ref{fig:ABC_quaia_G20.0_free_results}.}
    \label{fig:ABC_catwise_free_results}
\end{figure}

Here we include the posterior distributions for the number-count dipole amplitude and direction in the seven quasar samples obtained from Approximate Bayesian Computation (ABC), the forward-modeling approach described in Section~\ref{sec:BFM_method}.
Figure~\ref{fig:ABC_quaia_G20.0_free_results} shows the posteriors for the two \quaia $\g20.0$ samples.
The inclusion of zodiacal light in the selection function shifts the inferred dipole closer to the expectation.
Figure~\ref{fig:ABC_quaia_G20.5_free_results} shows the analogous posteriors for the \quaia $\g20.5$ samples, with a similar trend in the dipole amplitude when the selection function includes zodiacal light.
Figure~\ref{fig:ABC_catwise_free_results} shows the \catwise results, for which the amplitude more closely matches the expectation.
Note that the inference is conducted in equatorial coordinates, so the $(\cos\theta,\phi)$ values in the plots transform to match the directions plotted in galactic coordinates in Figure~\ref{fig:dipole_dirs}.

\end{document}